\documentclass[aps,prd,twocolumn,superscriptaddress,nofootinbib,10pt]{revtex4-2}
\usepackage{amsmath,amssymb,graphicx,bm}

\newcommand{\kC}{k_{\mathrm{C}}}
\newcommand{\kP}{k_{P}}
\newcommand{\lC}{\lambda_{C}}
\newcommand{\wzb}{\Omega}
\newcommand{\bal}{\bm\alpha}
\newcommand{\bSig}{\bm\Sigma}

\begin{document}

\title{The electron as a rotational mode: Dirac equivalence,\\
local coupling and the decoupling\\
of ultraviolet mode weighting}

\author{Christian Rembe}
\email{christian.rembe@tu-clausthal.de}
\affiliation{Clausthal Technical University, Institute of Electrical
Information Technology, Leibnizstr.~28, 38678 Clausthal-Zellerfeld,
Germany}

\date{\today}

\begin{abstract}
An object-relative ultraviolet weighting of the electromagnetic mode content renders internal photon lines finite at one loop, but on the photon line alone it shifts the anomalous magnetic moment and the Lamb shift beyond experimental limits. This companion article resolves this conflict. To determine where the weighting can act, and to reconcile the point-like scattering of the electron with an extended wave function, the electron is described as a rotational mode, a wave function on the rotation group that is the quantum form of the zitterbewegung circulation. Its four states form a Dirac spinor: projected circulation velocity, position and spin axis reproduce the Dirac matrices, the sense of circulation distinguishes electron and positron, and the gyromagnetic factor is two. In position space a localized Dirac packet shows the circulation as a ring of flow about a spherically symmetric density. A virtual photon acts within the four states only through its monopole and dipole parts. If the weighting acted relative to the mode, the electron line would carry only this part of the coupling, which experiment again excludes. Heavier excited states of the mode cannot return the missing share, and spectral positivity rules out any channel of physical intermediate states, virtual pairs included. The weighting therefore cannot act on photon lines attached to charges, internal or external, and affects none of their observables; the mode is extended, but its coupling is local. It can act only where free modes are counted, as in the vacuum energy of graviton modes coherent over the causal region. An interaction at a charge takes the energy and momentum it requires from the modes there, with a weight that the commutation relation of
the field fixes independently of their number; how a thinned set of
modes supplies this weight remains to be worked out.
\end{abstract}

\maketitle

\section{Introduction}
\label{sec:intro}

In two preceding papers fields without rest mass were weighted
relative to the object with which they interact. For the
electromagnetic field the weighting $W$ multiplies the photon
propagator; real photons are weighted through their frequency in the
rest frame of the object, virtual photons through the Euclidean modulus
of their four-momentum, so that fluctuation amplitudes remain
Lorentz invariant~\cite{Rembe2026a}. With a crossover near the electron
Compton wave number $\kC=mc/\hbar$ this renders internal photon lines
finite at one loop and is consistent, at the accuracy of that
nonrelativistic estimate, with the Bethe estimate of the Lamb
shift~\cite{Bethe1947}, which fixes the crossover at the Compton scale
to within a factor of order unity. For the gravitational field the same construction, applied to
the free graviton modes in a causal resonator,
gives a vacuum energy density of the observed order~\cite{Rembe2026b}.

Two results of Ref.~\cite{Rembe2026a} define the problem addressed
here. First, the weighting cannot be applied to the electron line: since
the electron carries the charge, doing so generates a photon mass,
removes the measured running of the fine-structure constant, or ceases
to be a weighting of mode content. Second, the weighting on the photon
line alone changes two quantities that quantum electrodynamics predicts
without counterterm. At a crossover $k_{c}=\kC$ the anomalous magnetic
moment is lowered by $8.6\,\%$ and the slope of the Dirac form factor
changes by an amount that lowers the hydrogen 2S level by about
$33\,\mathrm{MHz}$. Both are excluded by experiment~\cite{Fan2023}.
The weighting can therefore not act on the photon line as it stands.
Either the electron carries a structure that compensates it, or the
weighting does not act on photon lines attached to charges at all.
Deciding between the two requires a description of the electron on the
Compton scale; it has to be derived rather than fitted.

This paper closes a point left open in Ref.~\cite{Rembe2026a}. Its question is which description of the electron is
consistent with both the Compton scale at which the Bethe integral ends
and the precision of quantum electrodynamics, and where, given this
description, the weighting can act. The same description has to
reconcile two facts: the electron scatters as a point, and its wave
function is extended. The answer has two parts.
(1) If the electron is localized at all, it is localized rotationally
(Sec.~\ref{sec:weighting}). It is described here as a
\emph{rotational mode}, in its simplest form a wave function on the
rotation group whose body projection of its angular momentum is
$\pm\frac12\hbar$, the quantum form of the zitterbewegung circulation
that has been discussed since
Schr\"odinger~\cite{Schroedinger1930,Breit1928,Huang1952,
BarutBracken1981,BarutZanghi1984,Hestenes1990,Rivas2001}. A localized
Dirac packet serves as a candidate for the mode in position space
(Sec.~\ref{sec:candidate}): a spin-up part without phase winding and a
spin-down part whose phase winds once about the spin axis, both with
total projection $\frac12\hbar$, whose interference is a ring of flow
about a spherically symmetric density. The part with winding stems from
the momentum spread; its share grows with the localization, is kept when
a free packet spreads (Sec.~\ref{sec:packet_motion}), and in
hydrogen-like ions reduces the $g$ factor of the bound electron. Under a
rotation about the spin axis both parts acquire half the angle of
rotation as phase, so that the packet changes sign after $2\pi$. In interactions, the extended mode of
a single electron exchanges momentum and energy locally, just as an
extended mode of a laser resonator exchanges photons locally with an
atom or molecule inside it (Sec.~\ref{sec:consequences}).
(2) Its four states, two spin orientations times two senses of
circulation, form a Dirac spinor (Sec.~\ref{sec:dirac}). Expanded in
multipoles about the mode, a virtual photon acts within the four states
only through its monopole and dipole parts, since a particle of spin
$\frac12$ has no static moments beyond dipole order. Their share is the
part of the photon coupling that the states of the mode can carry; on
its own it would again shift the anomalous moment and the Lamb shift
(Sec.~\ref{sec:deficit}). The higher multipoles lead out of the four
states. Their share cannot be returned by the heavier excited states of
the mode (Sec.~\ref{sec:excited}), and, by spectral positivity, not by
any channel of physical intermediate states, virtual
electron--positron pairs included (Sec.~\ref{sec:positivity}).
\emph{Consequently the weighting cannot act on photon lines attached to
charged particles:} the photon coupled to a charge is the unweighted
photon of quantum electrodynamics. This holds for
internal and for external photon lines. Physically, a photon exchanged
with a charge depends on the local density of modes at the charge,
which the commutation relation of the field fixes, not on their number
(Secs.~\ref{sec:positivity} and~\ref{sec:open}).

The weighting therefore decouples from all observables of charged
particles. It can remain effective only where free modes, modes of the
field that are not attached to a charge at a vertex, are counted, that
is, for the vacuum energy of free modes that remain coherent over the
causal region; among the known fields this is the gravitational field
(Sec.~\ref{sec:consequences}). The
construction is equivalent to the Dirac equation, not an extension of
it; mass and charge remain input parameters. A structure of the
electron on the Compton scale is rotational, since a localized field of
spin $\frac12$ carries its spin in a circulating
flow~\cite{Ohanian1986,Sebens2019}; the rotational mode used
here is the simplest one: the lowest representation on the smallest
configuration space that admits half-integer spin, with four states and
no degrees of freedom beyond those of the Dirac equation. Providing it,
determining with it where the weighting can act, and showing how it
reconciles the point-like scattering of the electron with its spin and
magnetic moment is the purpose of this paper.

\section{Mode weighting and its localization radius}
\label{sec:weighting}

\subsection{One relation for the mode spacing}

A mode of angular frequency $\omega$ carries the energy $\hbar\omega$
and hence the effective mass $\hbar\omega/c^{2}$. If this energy is
localized within a radius $R$, its gravitational self-energy is
$\Delta E\sim -G\hbar^{2}\omega^{2}/(Rc^{4})$, with an order-unity
factor set by the uncertainty of the localization. Following
Ref.~\cite{Rembe2026a}, this energy sets the spacing of the modes: with
$\omega=ck$, neighbouring modes are separated by
\begin{equation}
  \Delta k\sim\frac{k^{2}}{\kP^{2}R},
  \qquad \kP=\sqrt{c^{3}/\hbar G},
  \label{eq:master}
\end{equation}
and there are no further modes in between. Each additional quantum adds
its own energy within $R$ and detunes the mode by $\Delta k$; in a free
field each detuned frequency counts as a mode of its own, so that modes
closer than $\Delta k$ are not distinct. The localization radius is the
only field-dependent input. For a mode localized by its own wavelength,
$R=\pi/(2k)$, a quarter of the wavelength, so that a half wave fits
across the region, the spacing grows as $k^{3}$ and the density of modes is
thinned as $k^{-3}$; for a mode localized by a fixed causal boundary the
spacing grows as $k^{2}$ and the thinning is
$k^{-2}$~\cite{Rembe2026b}. The weight relative to an object is the
product of this thinning and the overlap of the mode with the object,
which grows as $k^{3}$ up to the size of the
object~\cite{Rembe2026a}. Below the crossover $k_{c}$ set by the size
of the object the two compensate, so that $W=1$; above it $W$ falls as
$(k_{c}/k)^{3}$. Only the scaling of Eq.~\eqref{eq:master} enters $W$,
not the magnitude of $\Delta k$, which relative to $k$ is of the order
$(k/\kP)^{2}$. This form of Ref.~\cite{Rembe2026a} is recalled because
it defines the question; for lines attached to charged particles it is
superseded by Sec.~\ref{sec:decoupling}, where the photon weight is one.

\subsection{Localization of a massive fermion}

Equation~\eqref{eq:master} localizes a mode in space, by its own
wavelength or by a boundary, as a standing wave. For a massive fermion
this fails for three independent reasons.

First, a spinor field cannot have a nodal surface. For a second-order
wave equation the value of the field on a surface and its normal
derivative are independent, so that a standing wave can vanish on a
surface while its normal derivative does not. The Dirac equation is of
first order,
$-i\hbar c\,\bal\!\cdot\!\nabla\psi=(E-\beta mc^{2})\psi$, and
since $(\bal\!\cdot\!\hat{\bm n})^{2}=1$ it fixes the normal
derivative of $\psi$ on any surface with normal $\hat{\bm n}$ by the
values of $\psi$ on that surface. If $\psi$ vanishes on a surface, so
does its normal derivative. Every component then has vanishing value and
vanishing normal derivative there and, as a solution of a second-order
equation (for the free field the Helmholtz equation), vanishes
identically. The condition is imposed on the surface only; that the
field then vanishes in the whole volume is a consequence of the equation
of first order. A Dirac field can be confined only by conditions that
constrain half of its components, as in the bag
model~\cite{Chodos1974,BerryMondragon1987}. They make the normal
current vanish at the boundary, but they produce no node.

Second, and more fundamentally, the translational wave number of a
particle at rest vanishes, so that there is no spatial periodicity from
which a standing wave could be formed.

Third, the spacing of Eq.~\eqref{eq:master} arises because each
additional quantum detunes the mode further. A fermion mode holds at
most one quantum (Sec.~\ref{sec:candidate}), so that no such sequence of
detuned frequencies forms. A thinning of the mode content can arise only
in fields whose modes take many quanta, as those of the photon and the
graviton do.

What a massive particle has instead is a rest frame, and with it a
rotational degree of freedom. The little group of a massive particle is
the rotation group, whose double cover $\mathrm{SU}(2)$ carries
half-integer spin, and that of a massless one is $\mathrm{ISO}(2)$; the
Pauli--Lubanski invariant is~\cite{Ryder1995}
\begin{equation}
  w^{\mu}w_{\mu}=-\,m^{2}c^{2}\,s(s+1)\hbar^{2},
  \label{eq:pauli_lubanski}
\end{equation}
where $w^{\mu}$ is the Pauli--Lubanski vector and $s$ the spin quantum
number, $s=\frac12$ for the electron. The invariant vanishes for $m=0$,
so that spin as a rotation in the rest frame requires rest mass. The
localization of a massive fermion is therefore taken to be rotational.
Its gravitational self-interaction plays no role in what follows: the
analogue of Eq.~\eqref{eq:master} for a rest energy $mc^{2}$ localized
on the Compton scale is of relative order $(m/m_{P})^{2}\approx10^{-45}$
for the electron, with the Planck mass $m_{P}=\hbar\kP/c$, far too small
to shape its structure. The mass is an input, and the weighting enters
only through the photon field.

\section{The rotational mode}
\label{sec:mode}

\subsection{The zitterbewegung circulation}

The velocity operator of the Dirac equation is $c\bal$, whose
components have the eigenvalues $\pm c$~\cite{Breit1928}. The free
position operator contains a component oscillating at the angular
frequency $2mc^{2}/\hbar$ with amplitude $\hbar/2mc$, the
zitterbewegung~\cite{Schroedinger1930}, and the spin can be read as the
angular momentum of this internal motion~\cite{Huang1952,
BarutBracken1981}. Classical and semiclassical models built on this
picture place the charge on a circulation at $c$ around the centre of
mass~\cite{BarutZanghi1984,Hestenes1990,Rivas2001}, and the Dirac field
itself can be written as a relativistic fluid with an internal spin
density~\cite{Takabayasi1957}. With radius $R$,
angular frequency $\wzb=c/R$ and angular momentum $L=ER/c$, the three
conditions $v=\wzb R$, $v=c$ and $L=s\hbar$ leave one free parameter
and give
\begin{equation}
  E=s\hbar\wzb,\qquad
  R=\frac{s\hbar}{mc},\qquad
  \wzb=\frac{mc^{2}}{s\hbar},
  \label{eq:E_s_hbar_Omega}
\end{equation}
that is, $R=\hbar/2mc$ and $\wzb=2mc^{2}/\hbar$ for $s=\frac12$, the
amplitude and frequency of the zitterbewegung~\cite{Hestenes1990}. The
circulation wave number $E/\hbar c=s/R$ gives the phase advance $2\pi
s$ per circuit, antiperiodic for half-integer spin.

None of this goes beyond the Dirac equation. The question is what
replaces the classical ring when the circulation is treated as a quantum
mode.

\subsection{A wave function on the rotation group}
\label{sec:rotor}

The configuration space of a rigid rotation is the rotation group.
Wave functions on it are expanded in Wigner D-functions~\cite{Varshalovich1988},
\begin{equation}
  \psi(u)=\sum_{j,m_L,m_B}c^{\,j}_{m_Lm_B}\,\sqrt{2j+1}\;
  D^{\,j}_{m_L m_B}(u)^{*},
  \label{eq:rotor_wf}
\end{equation}
where $u\in\mathrm{SU}(2)$ is the orientation of the mode, the rotation that carries the
body frame into the laboratory frame, parametrized by the Euler angles
$(\alpha_{E},\beta_{E},\gamma_{E})$; $j$ is the angular-momentum
quantum number, $m_L$ the projection on a laboratory axis and $m_B$ the
projection on the body axis. For the electron $j=s=\frac12$. The body
frame rotates with the circulation: its $z$-axis is the axis of
rotation, and its $x$-axis is the instantaneous direction of
circulation. Experiments couple only to laboratory operators, and $m_B$
enters observables only through its sign, that is, through the Dirac
matrix $\beta$ (Sec.~\ref{sec:dirac}). Rotations of the laboratory frame act on $m_L$ and generate the spin $\bm J$;
rotations about the body axis act on $m_B$. Half-integer $j$ occur only if
all three Euler angles are retained and the third runs over $4\pi$, so that
the configuration space is $\mathrm{SU}(2)$, neither the two-sphere nor the
rotation group $\mathrm{SO}(3)$~\cite{BoppHaag1950}. On the two-sphere, where
the third angle is absent, Pauli's criterion excludes half-integer $j$, since
the angular-momentum operators then lead out of the space of regular
solutions~\cite{Pauli1939}. For a rigid body the configuration space is
$\mathrm{SO}(3)$, and single-valuedness of the wave function on it restricts
$j$ to integer values~\cite{BoppHaag1950}. Extended
field configurations can nevertheless carry half-integer spin: if the
topology of their configuration space admits it, they are quantized
through collective orientation coordinates in $\mathrm{SU}(2)$, subject
to the constraint of Finkelstein and
Rubinstein~\cite{FinkelsteinRubinstein1968}. In this way the Skyrmion is
quantized as a nucleon of spin $\frac12$~\cite{ANW1983}, and the
fermionic quantization of the Hopf solitons of the Faddeev--Hopf model
has been analysed in part through the Hopf fibration that relates them
to the Skyrme model~\cite{AucklySpeight2006,KruschSpeight2006}. The
rotational mode takes $\mathrm{SU}(2)$ as its configuration space;
which field configuration supplies this topology for the electron is
left open (Sec.~\ref{sec:open}). The
orientations that share one direction of the spin axis differ only by a
rotation about that axis. In $\mathrm{SU}(2)$, the three-sphere, they
form a circle, and the three-sphere is the union of these circles over
the two-sphere of axis directions. This is the Hopf
fibration~\cite{Hopf1931,Urbantke2003}, and each circle is a Hopf fiber.
The third Euler angle is the position along the fiber over the direction
of the spin axis; it enters as $e^{im_B\gamma_{E}}$ and returns after
$4\pi$ for $m_B=\pm\frac12$, since a fiber of $\mathrm{SU}(2)$ is
traversed once only by a rotation through $4\pi$. The classical ring is
the image of this fiber.

For spin $\frac12$ the body projection takes the two values
$m_B=\pm\frac12$. With the identification of the internal angle with
the circulation, $\gamma_{E}=\wzb t$, the sign of $m_B$ is the sense of
circulation about the spin axis. The quantum object called the
\emph{rotational mode} in this paper is the space spanned by
$D^{1/2}_{m_Lm_B}$ with $m_L,m_B=\pm\frac12$: four states.

Explicitly, with the Euler angles of App.~\ref{app:projections},
\begin{equation}
  D^{1/2}_{m_Lm_B}(u)^{*}=e^{im_L\alpha_{E}}\,
  d^{1/2}_{m_Lm_B}(\beta_{E})\,e^{im_B\gamma_{E}},
  \label{eq:D_half}
\end{equation}
with $d^{1/2}_{\pm\frac12,\pm\frac12}=\cos(\beta_{E}/2)$ and
$d^{1/2}_{\pm\frac12,\mp\frac12}=\mp\sin(\beta_{E}/2)$. The first two
Euler angles are the azimuth and the polar angle of the spin axis, the
third is the position on the Hopf fiber, so that the wave function is
an amplitude for the orientation of the mode. Its modulus squared,
$2\,|D^{1/2}_{m_Lm_B}|^{2}=1+4m_Lm_B\cos\beta_{E}$, shows that the spin
axis is never sharp: for $m_L=m_B=\frac12$ its direction is distributed
as $1+\cos\beta_{E}$ about the laboratory axis, with mean
$\langle\cos\beta_{E}\rangle=\frac13$, the factor that reappears in the
projections of Sec.~\ref{sec:dirac}. For integer $j$ and body projection
zero, $D^{j}_{m_L0}$ reduces to the spherical harmonic $Y_{jm_L}$ of the
direction of the spin axis and does not depend on $\gamma_{E}$, as for an
orbital; the rotational mode is the case of half-integer body
projection, for which the third angle cannot be dropped.

\subsection{Magnitude of the angular momentum}

The classical condition for the angular momentum $L=s\hbar$ uses the
projection of the spin; the magnitude is $\sqrt{s(s+1)}\,\hbar$.
Repeating Eq.~\eqref{eq:E_s_hbar_Omega} with the magnitude gives the
effective radius
\begin{equation}
  R_{\rm eff}=\sqrt{s(s+1)}\,\frac{\hbar c}{E}=\frac{\sqrt3}{2}\,\lC,
  \qquad
  R_{\rm eff}^{2}=\frac34\,\lC^{2},
  \label{eq:Reff}
\end{equation}
with the reduced Compton wavelength $\lC=\hbar/mc$. The value $\frac34\lC^{2}$ is the mean square
displacement that produces the Darwin term of the Dirac equation,
$H_{\rm D}=(\hbar^{2}/8m^{2}c^{2})\nabla^{2}V=\frac16\langle\delta
r^{2}\rangle\nabla^{2}V$. The same ratio $s(s+1)/s^{2}=3$ relates the
squared magnitude of the Dirac velocity, $c^{2}\bal^{2}=3c^{2}$, to the
square of its eigenvalues~\cite{Breit1928}. It appears again in the
next section as the normalization that turns projected vector operators
of the rotational mode into Dirac matrices.

\subsection{The rotational mode in position space}
\label{sec:candidate}

The rotational mode is defined on the configuration space of a
rotation, and its four states are labelled by the two indices of
Eq.~\eqref{eq:rotor_wf}: $m_L$, the projection of the spin on a
laboratory axis, and $m_B$, the sense of circulation.
Section~\ref{sec:dirac} shows that they are the four components of a
Dirac spinor: $m_B=+\frac12$ labels the upper components,
$m_B=-\frac12$ the lower ones, and $m_L$ the spin within each pair. A
state of the mode that is also localized in space assigns these four
amplitudes to every point and is therefore a Dirac spinor field
$\psi(\bm r)$. Its spatial profile is not fixed by the construction, but
the Dirac field indicates its main features. In a localized state the
spin is carried by a circulating flow: the Gordon decomposition splits
the current into a convective part and a magnetization part
$\propto\nabla\times(\psi^{\dagger}\beta\bm\Sigma\psi)$, with the Dirac spin
matrices $\bm\Sigma$, which circulates about the spin axis in any wave
packet~\cite{Ohanian1986,Sebens2019}.

\begin{figure*}[t]
\includegraphics[width=\textwidth]{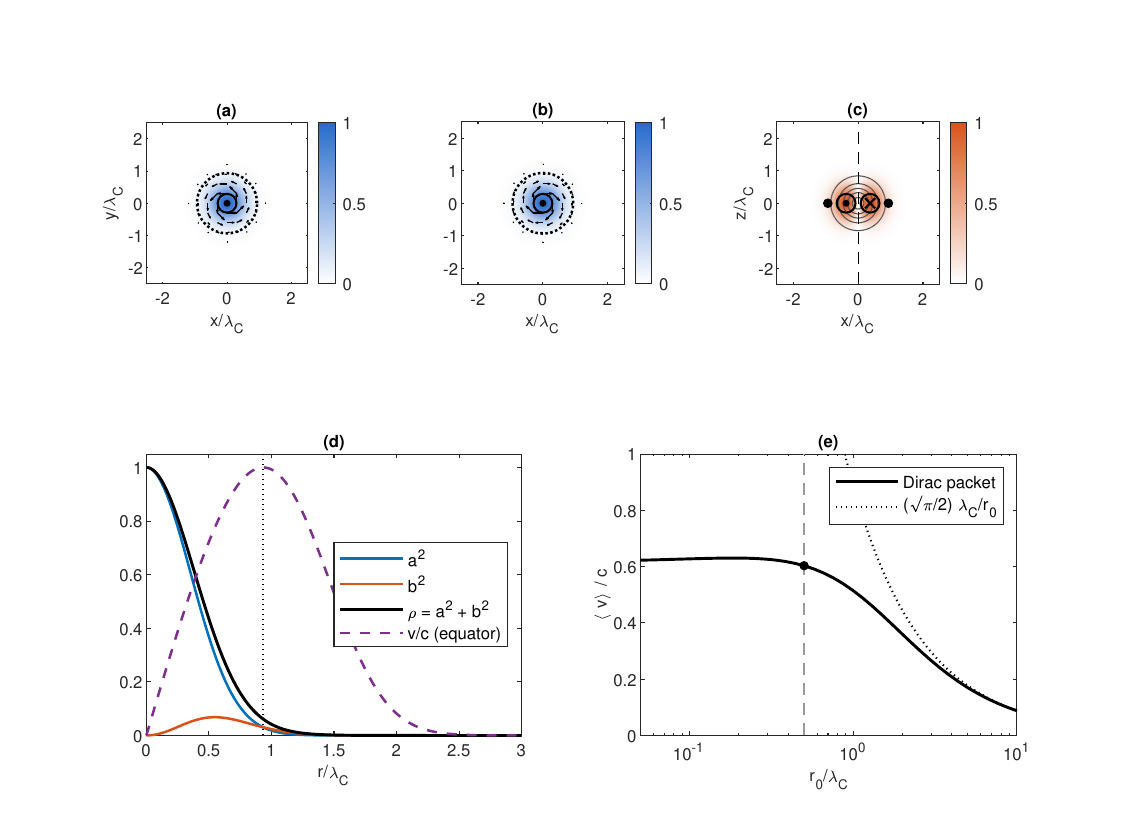}
\caption{Candidate for the rotational mode in position space,
Eqs.~\eqref{eq:candidate} and \eqref{eq:candidate_flow}: free packet of
radius $r_{0}=\lC/2$ at the instant of strongest localization with spin up along $z$, the quantization axis; for any other axis the picture is the same, rotated.
(a)~Electron: density $\rho$ in the plane perpendicular to the spin
(spin pointing out of the plane, $\odot$), normalized to its central
value, with the circulating flow $\rho\bm v$ (arrows, length increasing
with $|\rho\bm v|$). The dotted circle marks the ring where $a=b$ and
the flow reaches $c$. (b)~Negative-frequency counterpart, which
describes the positron: same density, opposite sense of circulation.
(c)~Electron in a section through the spin axis: magnitude of the flow
$|\rho\bm v|$, normalized to its maximum, with contours of the density
at $\rho=0.1,0.3,\dots,0.9$ (thin circles). The flow leaves the plane on
one side of the axis ($\odot$) and enters it on the other ($\otimes$);
it forms a torus, the density does not. Black dots: $v=c$ on the equator of
the sphere $a=b$. (d)~Radial profiles of $a^{2}$, $b^{2}$ and
$\rho=a^{2}+b^{2}$, normalized to the central density, and local speed
$v/c$ in the equatorial plane. (e)~Density-weighted mean speed
$\langle v\rangle=\int|\rho\bm v|\,d^{3}r/\!\int\rho\,d^{3}r$ versus the
packet radius; dotted: nonrelativistic limit
$(\sqrt\pi/2)\,\hbar/(m r_{0})$. Computed with MATLAB R2024b.}
\label{fig:candidate}
\end{figure*}

For a free electron this circulation can be given explicitly. A packet
of positive frequency with angular momentum $\frac12$ and positive
projection on the spin axis has, at the instant of its strongest
localization, the form
\begin{equation}
  \begin{aligned}
  \psi(\bm r)&=N\!\int\! d^{3}p\;
  e^{-r_{0}^{2}p^{2}/2\hbar^{2}}\,e^{i\bm p\cdot\bm r/\hbar}
  \begin{pmatrix} \chi_{\uparrow}\\[2pt]
     \dfrac{c\,\bm\sigma\!\cdot\!\bm p}{E_{p}+mc^{2}}\,\chi_{\uparrow}
  \end{pmatrix}\\
  &=\begin{pmatrix} a(r)\,\chi_{\uparrow}\\
                  i\,b(r)\,\bm\sigma\!\cdot\!\hat{\bm r}\,\chi_{\uparrow}
  \end{pmatrix},
  \end{aligned}
  \label{eq:candidate}
\end{equation}
with packet radius $r_{0}$, the Pauli matrices $\bm\sigma$, the Pauli
spinors $\chi_{\uparrow}=(1,0)^{T}$ and $\chi_{\downarrow}=(0,1)^{T}$ of
positive and negative projection on the spin axis,
$E_{p}=(c^{2}p^{2}+m^{2}c^{4})^{1/2}$ and a normalization constant $N$.
The angular integration leaves real radial amplitudes:
$a(r)\propto\exp(-r^{2}/2r_{0}^{2})$, and $b(r)$ follows from a
one-dimensional integral over $p$. The upper components have orbital
angular momentum $l=0$, the lower ones $l=1$, coupled with the spin to
$j=\frac12$. Density and flow follow as
\begin{equation}
  \begin{gathered}
  \rho=\psi^{\dagger}\psi=a^{2}+b^{2},\qquad
  \rho\,\bm v=c\,\psi^{\dagger}\bm\alpha\,\psi
     =2c\,a\,b\,\sin\vartheta\;\hat{\bm e}_{\varphi},\\
  \frac{v}{c}=\frac{2ab\sin\vartheta}{a^{2}+b^{2}}\le1 ,
  \end{gathered}
  \label{eq:candidate_flow}
\end{equation}
where $\vartheta$ is the polar angle from the spin axis. The density
contains no interference term and is largest at the centre; the flow
consists of interference terms only and circulates about the spin axis
[Fig.~\ref{fig:candidate}(a)]. It reaches $c$ in the equatorial plane where $a=b$. The magnitude of
the flow forms a torus about the spin axis, vanishing at the centre and
on the axis [Fig.~\ref{fig:candidate}(c)]. The density cannot form such
a ring: for $j=\frac12$ its multipoles of rank two and higher vanish,
and the dipole vanishes by parity, so it is spherically symmetric. The
circulation of the rotational mode thus appears as a ring of flow, not
of density.

Figure~\ref{fig:candidate} shows the packet for $r_{0}=\lC/2$. The flow
reaches $c$ on the ring $r\approx0.93\,\lC$, where the density has
dropped to $6\%$ of its central value [Fig.~\ref{fig:candidate}(d)].
Averaged over the density, the
circulation speed is $\langle v\rangle\simeq(\sqrt\pi/2)\,\hbar/(m
r_{0})$ for $r_{0}\gg\lC$; it stops growing near $r_{0}\approx\lC/2$
and stays between $0.60\,c$ and $0.63\,c$ for any stronger
localization, as the lower components approach the weight of the upper
ones. The rotational mode, with its circulation at $c$ on the radius
$\hbar/2mc$, corresponds to this regime of strongest localization; the
correspondence is qualitative.

The packet of negative frequency follows from Eq.~\eqref{eq:candidate}
with the roles of the upper and lower components interchanged,
$\psi=(-i\,b\,\bm\sigma\!\cdot\!\hat{\bm r}\,\chi_{\uparrow},\;
a\,\chi_{\uparrow})^{T}$. It has the same density and the same angular
momentum, but its flow circulates in the opposite sense,
$\rho\,\bm v=-2c\,a\,b\,\sin\vartheta\,\hat{\bm e}_{\varphi}$
[Fig.~\ref{fig:candidate}(b)]. This is the position-space form of the sign of $\beta$ that distinguishes
particle and antiparticle in the rotational mode. In the
charge-conjugate description, where the positron is again a packet of
positive frequency, the reversal appears in the charge current relative
to the spin, which makes the magnetic moment of the positron parallel
to its spin.

\begin{figure*}[t]
\includegraphics[width=\textwidth]{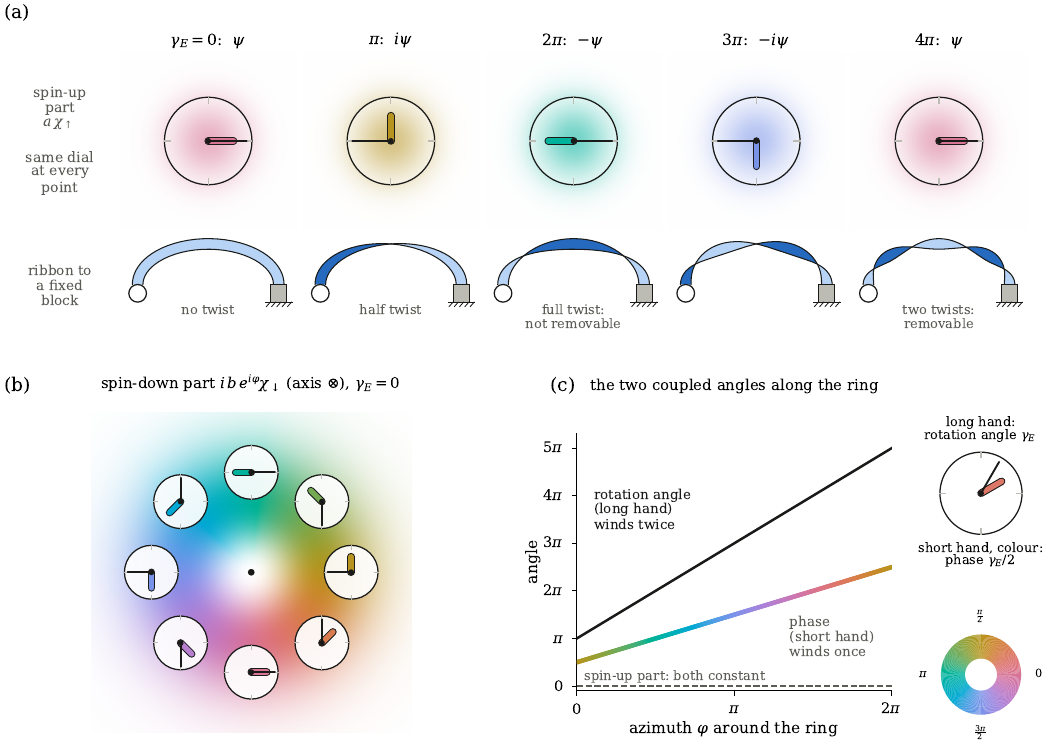}
\caption{Rotation angle and phase of the packet of
Fig.~\ref{fig:candidate} ($r_{0}=\lC/2$) in the plane perpendicular to
the spin, shown on dials. Long hand: rotation angle $\gamma_{E}$ of the
mode about the local spin axis, the position on the Hopf fiber
(Sec.~\ref{sec:rotor}); for the electron at rest $\gamma_{E}=\wzb t$.
Short hand and colour: phase of the amplitude, $\gamma_{E}/2$, counted
as in Eq.~\eqref{eq:rotor_wf} with $m_B=\frac12$; for an active rotation
by $\Theta$ it is $-\Theta/2$. Opacity: density of the respective part,
normalized to its maximum ($b_{\max}\approx0.26\,a(0)$). The dials show
angles, not flows; the flow is the interference of the two parts,
Eq.~\eqref{eq:flow_interference}. (a)~Spin-up part
$a\,\chi_{\uparrow}$, $m_l=0$, $m_s=+\frac12$, for
$\gamma_{E}=0,\pi,\dots,4\pi$; the dial is the same at every point.
After $2\pi$ the orientation is restored and the amplitude has changed
sign; after $4\pi$ both are restored. Below, in a side view with the
spin axis pointing up: a ribbon attached, as in
Fig.~\ref{fig:pauli}(a), to the top of the electron, on its spin axis,
and to the top of a fixed block. Its end at the electron turns with the
long hand (light face: long hand to the right; dark face: to the left),
so that the ribbon carries the twist $\gamma_{E}$. With both ends held
fixed in position and orientation, it cannot be removed after $2\pi$ and
can be removed after $4\pi$; at $\gamma_{E}=2\pi$ it has
the form of Fig.~\ref{fig:pauli}(a) after the exchange.
(b)~Spin-down part $i\,b\sin\vartheta\,e^{i\varphi}\chi_{\downarrow}$,
$m_l=1$, $m_s=-\frac12$, with $\sin\vartheta=1$ in this plane (spin
axis into the plane, $\otimes$), at $\gamma_{E}=0$; the spin-up part of
the lower components, $\propto\cos\vartheta$, vanishes in this plane.
At every point the long hand stands at twice the angle of the short
hand. As $\gamma_{E}$ advances, every dial turns together with the dial
of (a), so that the phase of the spin-down part relative to the spin-up
part, and with it the flow, stays fixed. (c)~Both angles along the ring versus the azimuth $\varphi$: the
phase winds once, which is the orbital angular momentum $m_l=1$, and
the rotation angle twice; for the spin-up part both are constant
(dashed). The phase starts at $\pi/2$ and the rotation angle at $\pi$
because of the factor $i$ of the lower components, which makes the flow
azimuthal, Eq.~\eqref{eq:flow_interference}. Both parts have $m_l+m_s=\frac12$. Drawn with Claude Opus 5.5
(Anthropic).}
\label{fig:phase}
\end{figure*}

The packet consists of two parts (Fig.~\ref{fig:phase}). With
$\bm\sigma\!\cdot\!\hat{\bm r}\,\chi_{\uparrow}
=(\cos\vartheta,\ \sin\vartheta\,e^{i\varphi})^{T}$, it contains a
spin-up part, $a\,\chi_{\uparrow}$ in the upper and
$i\,b\cos\vartheta\,\chi_{\uparrow}$ in the lower components, without
phase winding, and a spin-down part,
$i\,b\sin\vartheta\,e^{i\varphi}\chi_{\downarrow}$ in the lower
components, whose phase winds once about the spin axis
[Fig.~\ref{fig:phase}(a),(b)]. With $m_{l}$ and $m_{s}$ the projections
of the orbital angular momentum and of the spin on the spin axis in
units of $\hbar$, the spin-up part has $m_{l}+m_{s}=0+\frac12$ and the
spin-down part $m_{l}+m_{s}=1-\frac12$: it has reversed its spin and
carries one unit of orbital angular momentum in its winding. Both parts
thus have the same total projection $\frac12$. Within the lower
components the angular integration gives the spin-up part the weight
$\frac13$ and the spin-down part the weight $\frac23$, the weights of
orbital angular momentum one coupled with spin $\frac12$ to
$j=\frac12$. The same structure, a spin-reversed part that carries one
unit of orbital angular momentum, appears in relativistic electron
vortex beams~\cite{BliokhDennisNori2011}.

Neither part can be omitted, because the flow is their interference.
With the $z$ axis along the spin, the flow perpendicular to the spin
axis, written as a complex number, is
\begin{equation}
  \rho\,(v_{x}+i\,v_{y})
  =2c\,a\cdot i\,b\sin\vartheta\,e^{i\varphi} ,
  \label{eq:flow_interference}
\end{equation}
the product of the amplitude of the spin-up part in the upper components
and that of the spin-down part; since $i\,e^{i\varphi}$ is the azimuthal
unit vector in this notation, Eq.~\eqref{eq:flow_interference}
reproduces Eq.~\eqref{eq:candidate_flow}. The magnitude of the flow is
the product of the two amplitudes, its direction is their phase
difference, and each part alone has a density but no flow. Along a
circle about the spin axis the direction of a circulating flow turns
once, so the phase of the spin-down part has to wind once relative to
that of the spin-up part: the winding is the direction of the flow. The
reversal of the spin has the same origin. The components of the
velocity operator $c\bm\alpha$ perpendicular to the spin axis contain
$\sigma_{x}$ and $\sigma_{y}$, which reverse the spin, and the winding
supplies the unit of orbital angular momentum that keeps the total
projection at $\frac12$. The spin-up part of the lower components
carries no flow at this instant; it completes the coupling to
$j=\frac12$.

In the labels of Eq.~\eqref{eq:rotor_wf}, the spin-up part of the
upper components is the state $(m_L,m_B)=(+\frac12,+\frac12)$ and the
spin-down part is $(-\frac12,-\frac12)$. The transverse velocity,
$\alpha_{x}+i\alpha_{y}=\tau_{x}\otimes(\sigma_{x}+i\sigma_{y})$,
where $\tau_{x}$ exchanges the two values of $m_B$ and
$\sigma_{x}+i\sigma_{y}$ raises $m_L$ (Sec.~\ref{sec:dirac}), changes
both indices at once, so that the flow is the interference of
the two body projections. This is why the spin-down part, which carries
the ring and the winding, is not a state of the mode on its own. It lies
entirely in the lower components, $m_B=-\frac12$, the body projection
that alone describes the opposite sense of circulation, and alone it
carries no current. In the notation $|l,m_l\rangle$ and $|j,m_j\rangle$
it is
$|1,1\rangle|{\downarrow}\rangle=\sqrt{1/3}\,|\frac32,\frac12\rangle
+\sqrt{2/3}\,|\frac12,\frac12\rangle$: it contains total angular
momentum $\frac32$ with weight $\frac13$, which in the rotor belongs to
the excited states outside the four (Sec.~\ref{sec:excited}). The
spin-up part of the lower components removes this admixture, and the
part $m_B=+\frac12$ without winding makes the state an electron and
supplies the reference phase against which the winding becomes the
direction of the flow.

The share of the spin-down part grows with the localization. With $f$
the weight of the lower components in the norm, the expectation values
of the Dirac spin, $\hbar\Sigma_{z}/2$, and of the orbital angular
momentum, $L_{z}$, are $\hbar(\frac12-\frac23 f)$ and $\frac23\hbar f$;
only their sum is fixed. For $r_{0}=5\,\lC$, $f\approx0.014$ and the
packet is almost pure spin. For $r_{0}=\lC/2$, $f\approx0.28$, and
$0.19\,\hbar$ of the angular momentum $\frac12\hbar$ sits in the winding
of the circulating part. A smaller packet circulates faster
[Fig.~\ref{fig:candidate}(e)], and the ratio $b/a$, which fixes the
local speed through Eq.~\eqref{eq:candidate_flow}, grows accordingly.
The weight of the lower components nevertheless stays below that of
the upper ones: for every momentum they carry the fraction
$(E_{p}-mc^{2})/2E_{p}<\frac12$ of the norm, so that $f<\frac12$ in any
state of positive frequency, and the part without winding always
dominates.

The same two parts form the ground state of an electron bound to a
nucleus of charge $Ze$. The $1s$ state of the Dirac equation in the
Coulomb field has the form of Eq.~\eqref{eq:candidate}, with
$a,b\propto r^{\zeta-1}\exp(-Z\alpha r/\lC)$,
$\zeta=(1-Z^{2}\alpha^{2})^{1/2}$ and the fine-structure constant
$\alpha$~\cite[Sec.~36]{BLP1982}. Here the potential fixes the
localization, and the state does not spread: the orbital radius
$\lC/Z\alpha$ takes the place of $r_{0}$, and the momentum spread
$Z\alpha\,mc$ fixes the share of the winding part, as in the free
packet. The ratio $b/a=[(1-\zeta)/(1+\zeta)]^{1/2}$ is constant, the
weight of the lower components is $f=(1-\zeta)/2\approx Z^{2}\alpha^{2}/4$,
and by Eq.~\eqref{eq:candidate_flow} the flow has the speed
$v=Z\alpha\,c\sin\vartheta$ at every radius. With the expectation
values above, the projection of the Dirac spin is
$\langle\Sigma_{z}\rangle=1-\frac43f=(1+2\zeta)/3$, and the moment of
the flow, $\frac12\int\bm r\times\rho\bm v\,d^{3}r$, is
$\frac13(1+2\zeta)\,\hbar/2m$, reduced by the same factor. This is
Breit's $g$ factor of the bound electron,
$g=\frac23(1+2\zeta)$~\cite{Breit1928b}, the leading deviation from
$g=2$ in hydrogen-like ions; in hydrogen-like tin the bound-electron $g$
factor has been measured to $0.5$ parts per
billion~\cite{Morgner2023}. The share of the winding part grows as
the potential localizes the electron toward the Compton scale:
$f=1.3\times10^{-5}$ in hydrogen, $0.035$ in hydrogen-like tin with
$\lC/Z\alpha=2.7\,\lC$, and $0.13$ in hydrogen-like uranium with
$1.5\,\lC$, approaching the free packet of Fig.~\ref{fig:candidate}.
The flow would reach $c$ only at $Z\alpha=1$, the limit of the $1s$
state of a point nucleus. The reduction of $g$ is a result of the Dirac
theory; that it is the share of the part with winding is the reading
offered here.

The half-integer itself cannot appear as a spatial phase, since a wave
function that is single-valued in space admits only integer windings.
It appears in the behaviour under rotation. A rotation by an angle
$\Theta$ about the spin axis multiplies both parts by
$e^{-i\Theta/2}$, the spin-up part through its spinor phase and the
spin-down part through its orbital phase $-\Theta$ and its spinor phase
$+\Theta/2$. The rotation angle of the mode and the phase of its
amplitude are thus one angle read in two ways, coupled in the ratio
$m_B=\frac12$ [Fig.~\ref{fig:phase}(a)]. In the rotational mode the
rotation angle is the position $\gamma_{E}$ on the Hopf fiber and the
phase is $m_B\gamma_{E}$, entering as the factor $e^{im_B\gamma_{E}}$
(Sec.~\ref{sec:rotor}); for the electron
at rest $\gamma_{E}=\wzb t$, so that the oscillation of the amplitude
with the rest energy is this rotation. After $2\pi$ the orientation is
restored and every amplitude has changed sign, its phase advanced by
$\pi$, $\psi\to-\psi$;
only after $4\pi$ is the packet restored. A ribbon attached to the
electron on its spin axis and to a fixed point records the same as a
twist [Fig.~\ref{fig:phase}(a)]. With both ends held fixed in position
and orientation, and the ribbon otherwise free to move, the twist cannot
be removed after $2\pi$, but it can after $4\pi$, since a rotation
through $4\pi$, unlike one through $2\pi$, can be deformed continuously
into no rotation. In the spin-down
part the rotation angle depends on the position: along a circle about
the spin axis its phase winds once and its rotation angle twice
[Fig.~\ref{fig:phase}(b),(c)].

\begin{figure*}[t]
\includegraphics[width=\textwidth]{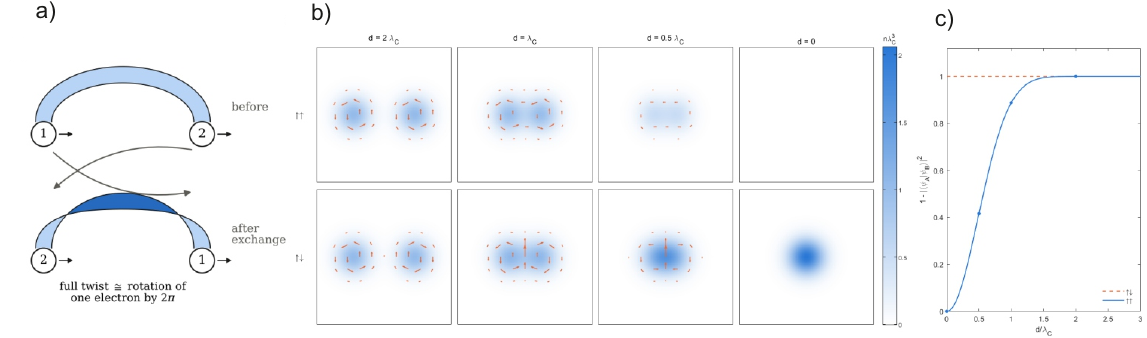}
\caption{Exclusion of two electrons from the same state. (a)~A ribbon
attached to the same point of both electrons, here their tops, is
untwisted before the exchange. Exchanging the electrons while keeping
their orientations (arrows) leaves it with one full twist, made of two
half-twists, marked $\pi$, at the places where the ribbon is seen
edge-on, as in Fig.~\ref{fig:phase}(a) at $\gamma_{E}=2\pi$. It is
equivalent to a rotation of one electron by $2\pi$, under which the mode
changes sign, and with both ends held fixed it cannot be removed. A
second exchange adds a second full twist; the twist of $4\pi$ can be
removed, and the state is restored. (b)~Two packets of
Fig.~\ref{fig:candidate} ($r_{0}=\lC/2$) centred at $\mp d/2$, for
$d=2\lC$, $\lC$, $\lC/2$ and $0$ (columns), with the same spin
($\uparrow\uparrow$, top) and with opposite spins ($\uparrow\downarrow$,
bottom), in the plane perpendicular to the spins; each panel is
$4.4\,\lC$ wide. Shading: one-particle density $\rho$ of the
antisymmetric state $\psi_{A}\otimes\psi_{B}-\psi_{B}\otimes\psi_{A}$ in
units of $\lC^{-3}$ (colour bar), not normalized, so that its integral is
twice the norm shown in (c); arrows: its flow, on a common scale in all
panels. For the same spin, density and flow fade as the packets approach
and vanish at $d=0$; between the packets the two circulations run
against each other, and the flow stops at the midpoint. For opposite
spins the overlap is zero and nothing fades. The packet with spin down,
pointing into the plane, circulates clockwise; about its own spin this
is the same sense as for the packet with spin up, and both are
electrons [Fig.~\ref{fig:candidate}(b) shows the opposite sense]. The
circulations run together between the packets, and at $d=0$ both
electrons occupy the same packet, with twice the density, and their
flows cancel. (c)~Norm of the antisymmetric state,
$1-|\langle\psi_{A}|\psi_{B}\rangle|^{2}$ (up to the factor 2), versus
the separation $d$, computed with the full packets: for the same spin
(solid) it falls to zero as $d\to0$, for opposite spins (dashed) it
stays one; dots: the separations of (b). Panel (a) was drawn with
Claude Opus 5.5 (Anthropic); panels (b) and (c) were computed with
MATLAB R2024b.}
\label{fig:pauli}
\end{figure*}

The mode has the structure that the standard argument for Fermi statistics requires. It contains
both senses of circulation, the two signs of the rest energy. If a mode
could be occupied by more than one quantum, as commuting field
operators would allow, the opposite sense would make the energy
unbounded from below; anticommuting operators restrict every mode to
occupation zero or one and turn the opposite sense into a positron of
positive energy~\cite{Pauli1940}. Two electrons in the same mode
therefore give $\Psi=\psi_{A}\otimes\psi_{B}-\psi_{B}\otimes\psi_{A}
\equiv0$. As two packets of the same spin are brought together, their density and
flow fade out [Fig.~\ref{fig:pauli}(b)], and the norm of $\Psi$,
$2(1-|\langle\psi_{A}|\psi_{B}\rangle|^{2})$, falls to zero
[Fig.~\ref{fig:pauli}(c)]. For opposite spins the overlap is zero and
the state persists; at zero separation both electrons occupy the same
packet, and their flows cancel. In orientation space the same sign appears as a
twist: for two oriented objects connected by a ribbon, an exchange can
be deformed continuously into a rotation of one of them by $2\pi$
[Fig.~\ref{fig:pauli}(a)]~\cite{FinkelsteinRubinstein1968,Feynman1987},
under which the mode changes sign [Fig.~\ref{fig:phase}(a)].

The packet is a candidate, not a derivation; what its amplitude
describes physically and how the charge enters are left open.

\section{Dirac equivalence, coupling and Lorentz behaviour}
\label{sec:dirac}

\subsection{The four states form a Dirac spinor}

Let $\hat{\bm n}$ be the direction of the circulation velocity,
$\hat{\bm e}$ the direction from the centre to the circulating element
and $\hat{\bm s}$ the spin axis, all functions on $\mathrm{SU}(2)$. Let
$P$ project onto the four states of the rotational mode. Writing the
states as $|m_B\rangle\otimes|m_L\rangle$, with Pauli matrices
$\bm\tau$ acting on $m_B$ and $\bm\sigma$ on $m_L$, the projections
are, by explicit integration over $\mathrm{SU}(2)$
(App.~\ref{app:projections}),
\begin{equation}
  3P\hat{\bm n}P=\tau_{x}\otimes\bm\sigma,\quad
  3P\hat{\bm e}P=\pm\,\tau_{y}\otimes\bm\sigma,\quad
  3P\hat{\bm s}P=\tau_{z}\otimes\bm\sigma ,
  \label{eq:projections}
\end{equation}
the sign of the middle relation depending only on the orientation
convention. In the standard representation, with $\beta=\tau_{z}$,
$\bal=\tau_{x}\otimes\bm\sigma$ and $\bSig=1\otimes\bm\sigma$, these
are
\begin{equation}
  3P\hat{\bm n}P=\bal,\qquad
  3P\hat{\bm e}P=\mp\,i\beta\bal,\qquad
  3P\hat{\bm s}P=\beta\bSig .
  \label{eq:dirac_ops}
\end{equation}
The direction of circulation becomes the Dirac velocity in units of
$c$; the position on the circulation, multiplied by $R=\lC/2$, becomes
the zitterbewegung displacement $\bm\xi=(i\hbar/2mc)\beta\bal$ of the
Dirac electron at rest, again up to orientation, with
$\bm\xi^{2}=\frac34\lC^{2}$ as in Eq.~\eqref{eq:Reff}; and the spin axis
becomes $\beta\bSig$. In each case the normalization factor is
$s(s+1)/s^{2}=3$. It is the factor that gives every component of a
projected unit vector the spectrum $\{\pm1\}$; it is fixed by this
requirement and not by the rotor dynamics, and it is the same factor
that relates $|c\bal|=\sqrt3\,c$ to the eigenvalues $\pm c$.

The rotational mode therefore carries the generators
\begin{equation}
  \bm J=\tfrac12\bSig,\qquad
  \bm K=\tfrac{3i}{2}\,P\hat{\bm n}P=\tfrac{i}{2}\,\bal ,
  \label{eq:generators}
\end{equation}
which satisfy $[J_{i},J_{j}]=i\epsilon_{ijk}J_{k}$,
$[J_{i},K_{j}]=i\epsilon_{ijk}K_{k}$ and
$[K_{i},K_{j}]=-i\epsilon_{ijk}J_{k}$. The four states transform in the
$(\frac12,0)\oplus(0,\frac12)$ representation, that is, as a Dirac
spinor. The Dirac matrix $\beta$ has the eigenvalue $2m_B$: the two
senses of circulation are the two signs of the rest energy, electron
and positron. A boost mixes them, as it mixes the upper and lower
components of a Dirac spinor, while positive-energy solutions remain
positive-energy solutions.

The result is close in substance to the derivation of the Dirac
equation from the internal algebra of the zitterbewegung by Barut and
Bracken~\cite{BarutBracken1981}, who identified the internal dynamics
with the Lie algebra of $\mathrm{SO}(3,2)$; Eq.~\eqref{eq:dirac_ops} realizes the same
structure on the configuration space of a rotation. As there, the
construction is an identity and not a derivation from weaker premises:
$\hbar$, $s=\frac12$ and the mass enter as input.

\subsection{Coupling and magnetic moment}

The Dirac current $ec\,\psi^{\dagger}\bal\psi$ is, by
Eq.~\eqref{eq:dirac_ops}, the current of a charge moving with the
normalized circulation velocity. Its magnetic moment follows from the
zitterbewegung displacement and velocity,
\begin{equation}
  \bm\mu=\frac{e}{4}\bigl(\bm\xi\times c\bal-c\bal\times\bm\xi\bigr)
  =\mp\frac{e\hbar}{2m}\,\beta\bSig ,
  \label{eq:mu_dirac}
\end{equation}
which is $g=2$ for $\bm S=\frac{\hbar}{2}\bSig$; this is the known
statement that the Dirac moment is the moment of the zitterbewegung
current~\cite{Huang1952}, and it is also the kinematic origin of $g=2$
in the classical models~\cite{Rivas2001}.

A charge rigidly attached to the body frame gives a different result.
Its moment is $\frac12ecR\,\hat{\bm s}$, whose projection is
$\frac{e\hbar}{4m}\cdot\frac13\beta\bSig$, so that $g=\frac13$. The
difference arises because the projection of a product of vector
operators is not the product of their normalized projections. A rigid
charge distribution is excluded; the rotational mode couples through
the Dirac current.

The same radius and the same gyromagnetic ratio appear in the
Kerr--Newman solution with the charge, mass and spin of the electron,
for which $a_{\rm KN}=J/mc=\hbar/2mc$ and
$g=2$~\cite{Carter1968,Israel1970,Lopez1984,Burinskii2008,
ArcosPereira2004}. The rotational mode does not use that solution, but
the coincidence of the scales is noted.

\subsection{Behaviour under boosts}

A circulating structure raises two questions when it moves. Its energy
could depend on the orientation of the spin relative to the direction
of motion, and its self-interaction could depend on its velocity.
Either would make the kinematics of the electron differ from that of
the Dirac equation. For the rotational mode neither occurs.

\paragraph*{Orientation.}
Let $\vartheta_{b}$ be the angle between the spin axis and the direction of the
boost, and $\varphi$ the azimuth of a point on the circulation, measured
from the projection of the boost direction onto the plane of
circulation. For a classical ring, the energy of the circulation seen
from a moving frame depends on these angles. The Lorentz contraction
along the boost makes the ring anisotropic and contributes terms
$\propto\sin^{2}\vartheta_{b}$ and the quadrupole term
$\propto\sin^{2}\vartheta_{b}\cos2\varphi$. The relativity of simultaneity
shifts the phase of the circulation between the leading and the
trailing side and contributes a dipole term $\propto\sin\vartheta_{b}\cos\varphi$.
A classical charged ring therefore has, in general, a mass that depends
on the orientation of its axis relative to its velocity.

For the rotational mode these angles are not numbers but operators on
its four states, and Eq.~\eqref{eq:dirac_ops} gives their projections.
The mode has total angular momentum $\frac12$. Since
$\frac12\otimes\frac12=0\oplus1$, every operator on the four states is,
with respect to rotations in the laboratory, a combination of scalars
and vectors; all parts of rank two and higher vanish (Wigner--Eckart
theorem). Hence:
(i)~$\sin^{2}\vartheta_{b}$ projects onto $\frac23$ times the unit, the same
number for every state, so that the orientation-dependent part of the
mass becomes an isotropic, scalar contribution;
(ii)~the quadrupole term, which is of pure rank two, vanishes;
(iii)~the dipole term becomes proportional to
$i\beta\,\bal\cdot\hat{\bm b}$, with $\hat{\bm b}$ the boost
direction. This operator anticommutes with $\beta$ and couples the two
senses of circulation, as the pair terms of the Dirac equation do.
No direction relative to the spin is singled out.

This is specific to spin $\frac12$. For every spin $j\ge1$ parts of
rank two survive, and the mass depends on the orientation of the spin.
For spin one with body projection $m_B=\pm1$, for instance,
$\sin^{2}\vartheta_{b}$ projects onto $\mathrm{diag}(0.6,\,0.8,\,0.6)$ for
$m_L=+1,0,-1$.

\paragraph*{Self-interaction.}
The isotropic part could still depend on the velocity if the
self-interaction of the mode did not transform as part of a
four-momentum. For a closed system, whose energy--momentum tensor is
conserved including all binding stresses, energy and momentum form a
four-vector; for static systems this is von Laue's
theorem~\cite{Laue1911}. The classical electron is the counterexample:
a charge distribution held together only by its own field is not in
equilibrium, and its field energy and momentum differ by the well-known
factor $\frac43$. Whether this is removed by a covariant evaluation in
the rest frame~\cite{Rohrlich1960} or signals the missing
binding~\cite{Faber2025} is still discussed. The rotational mode is
taken as a stable state with the input mass $m$. Its self-interaction,
evaluated in its rest frame or equivalently through the invariant
$p^{2}=m^{2}c^{2}$, is the same constant in every frame. It shifts the
mass and is already contained in $m$, and the relation
$E^{2}=p^{2}c^{2}+m^{2}c^{4}$ holds at every velocity.

\paragraph*{Kinematics.}
The kinematics is therefore that of the Dirac equation: collinear
boosts add their rapidities, and non-collinear boosts compose with the
standard Wigner rotation, which acts on the rotational mode as a
rotation in the laboratory index $m_L$.

\subsection{Localization and motion of the packet}
\label{sec:packet_motion}

The two parts of the packet of Sec.~\ref{sec:candidate} have different
origins in momentum space. The packet is a Gaussian in momentum of
width $\hbar/r_{0}$, and its upper components,
$a\propto\exp(-r^{2}/2r_{0}^{2})$, have in every direction the minimal
product of the uncertainties of position and momentum, $\hbar/2$. The
lower components are proportional to $c\,\bm\sigma\!\cdot\!\bm
p/(E_{p}+mc^{2})$ and exist only because the packet contains momenta
$\bm p\neq0$. A packet with the sharp momentum zero has no lower
components and no circulation in its interior; its spatial structure is
due entirely to its momentum spread, in accordance with the vanishing
translational wave number of a particle at rest
(Sec.~\ref{sec:weighting}). The circulation is this spread, ordered
about the spin axis. Its mean speed,
$\langle v\rangle\simeq(\sqrt\pi/2)\,\hbar/(m r_{0})$ for
$r_{0}\gg\lC$, is of the order of the momentum spread divided by $m$,
and its share of the angular momentum, $\frac23\hbar f$, grows with the
momentum spread. Free motion leaves the momentum distribution unchanged,
since every momentum component only acquires the phase
$e^{-iE_{p}t/\hbar}$. The packet spreads in position, but $f$, and with
it the division of the angular momentum between the two parts, keeps
the value it has at the instant of strongest localization. The part
with winding is a property of the momentum spread, not of the
instantaneous size of the packet; in a bound state the potential fixes both (Sec.~\ref{sec:candidate}).
An interaction localizes the packet again. A photon scattered by the electron records its position to about the photon wavelength $\lambda_{\gamma}$, and the reduced state of the electron becomes a mixture of packets localized to this resolution~\cite{JoosZeh1985}, each with a momentum spread of order $\hbar/\lambda_{\gamma}$, which the recoil supplies. Localization raises $f$, $f\simeq\frac38(\lC/r_{0})^{2}$ for $r_{0}\gg\lC$, about
$10^{-13}$ for localization by visible light. The part with winding reaches the share of Fig.~\ref{fig:candidate} only for a probe that resolves the Compton scale, as in Compton scattering.

Near $r_{0}\approx\lC/2$ the momentum spread exceeds $mc$. The
circulation then becomes no faster [Fig.~\ref{fig:candidate}(e)], the
lower components approach the weight of the upper ones, and an energy
uncertainty of order $mc^{2}$ would, in the field theory, create pairs.
The reduced Compton wavelength is therefore the limit to which the
electron can be localized~\cite[Sec.~1]{BLP1982}, and the rotational
mode, with its radius $\hbar/2mc$, lies at this limit: it corresponds
to the electron localized as strongly as possible.

A boost does not make the momentum sharp. For a packet moving with
speed $V$ it shifts the mean momentum to $\gamma mV$, with
$\gamma=(1-V^{2}/c^{2})^{-1/2}$, and leaves the spread: transverse to
the motion it is unchanged, along the motion it grows by about
$\gamma$, while the packet contracts by about $1/\gamma$. The product of
the uncertainties is unchanged; only the relative spread of the
momentum decreases. These statements hold for $r_{0}\gg\lC$. An
instant of the moving frame corresponds, across the packet, to
rest-frame times that differ by about $V r_{0}/c^{2}$, and a packet with
$r_{0}\approx\lC$ spreads appreciably within this time, so that they
then hold only approximately.

\begin{figure*}[t]
\includegraphics[width=\textwidth]{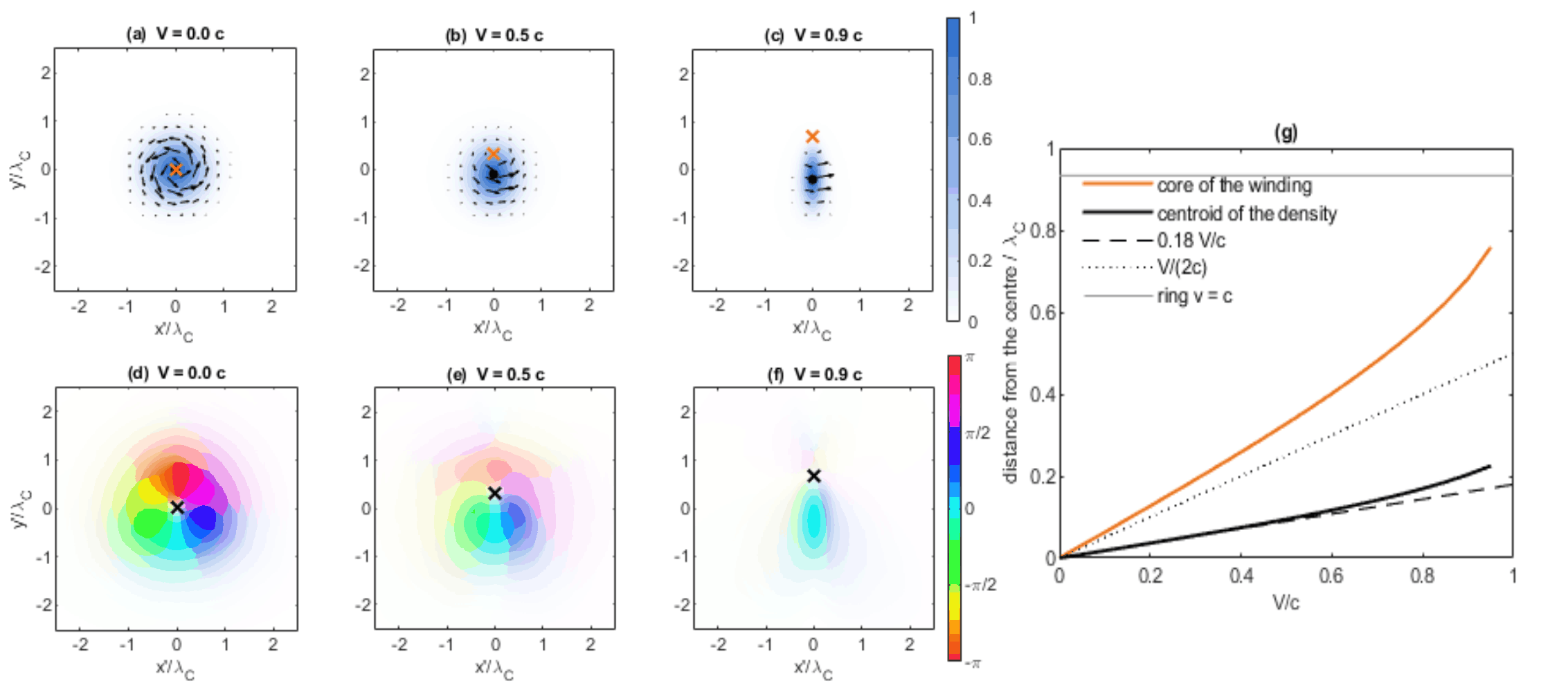}
\caption{The packet of Fig.~\ref{fig:candidate}, $r_{0}=\lC/2$, seen
from frames in which it moves along $x$ with $V=0$, $0.5\,c$ and
$0.9\,c$, at one instant of the moving frame, in the equatorial plane
(spin pointing out of the plane). (a)--(c)~Density $\rho'$, normalized
to its maximum, and flow $\rho'\bm v'$ (arrows, normalized in each
panel). The packet contracts along the motion. Drift and circulation
add below the centre and cancel above it. Dot: centroid of the density,
evaluated in three dimensions; cross: core of the winding.
(d)--(f)~Spin-down part of the lower components,
Eq.~\eqref{eq:boosted_part}. Colour: its phase relative to the spin-up
part of the upper components, which gives the direction of the flow as
in Eq.~\eqref{eq:flow_interference}; opacity: its magnitude. At rest the
winding is centred. In motion the part without winding,
$\propto\sinh(\eta/2)\,a$, is added, and the core moves to the side on
which the circulation runs against the motion. (g)~Distance of the core
(orange) and of the centroid of the density (black) from the centre
versus $V$. Dashed: first order, $0.18\,(V/c)\lC$; dotted:
$(V/c)\lC/2$, the limit $r_{0}\gg\lC$; horizontal: ring on which the
circulation reaches $c$. Computed with MATLAB R2024b.}
\label{fig:motion}
\end{figure*}

A boost along the spin axis keeps the symmetry about the axis. The
boost acts on the spinor through $\alpha_{z}$, which does not reverse
the spin; the projection $\frac12$ of the total angular momentum stays
sharp, the packet contracts along the axis, and the core of the winding
stays on the axis. A boost perpendicular to the spin, along $x$ with
rapidity $\eta$, $V=c\tanh\eta$, acts on the spinor as
$\cosh(\eta/2)+\sinh(\eta/2)\,\alpha_{x}$. The matrix $\alpha_{x}$
contains $\sigma_{x}$ and couples the spin-up part of the upper
components to the spin-down part of the lower ones, the two
amplitudes whose interference is the flow,
Eq.~\eqref{eq:flow_interference}. In the plane through the centre
perpendicular to the motion, which corresponds to the instant $t=0$ of
the rest frame, the spin-down part of the lower components becomes
\begin{equation}
  \bigl[\cosh(\eta/2)\,i\,b\sin\vartheta\,e^{i\varphi}
       +\sinh(\eta/2)\,a\bigr]\chi_{\downarrow} .
  \label{eq:boosted_part}
\end{equation}
The first term, with winding, stems from the momentum spread and
carries the circulation. The second, without winding, stems from the
mean momentum and carries, through its interference with the upper
components, the drift of the packet as a whole. Both lie in the same
component: on the side on which the circulation runs with the motion
they add, on the other side they cancel. The core of the winding, the
zero of Eq.~\eqref{eq:boosted_part}, therefore leaves the centre. In the
equatorial plane it lies where $b/a=\tanh(\eta/2)$, equivalently
$2ab/(a^{2}+b^{2})=V/c$: where the circulation in the rest frame runs
against the motion with the speed $V$, so that the flow vanishes there
in the moving frame [Fig.~\ref{fig:motion}(a)--(f)]. For $V\to c$ the
core moves out to the ring on which the circulation reaches $c$
[Fig.~\ref{fig:motion}(g)].

The density shows the same asymmetry. As the time component of the
current, it becomes $\rho'=\gamma(\rho+V\rho v_{x}/c^{2})$: it grows
on the side on which the circulation runs with the motion and decreases
on the other. Its centroid moves perpendicular to the motion and to the
spin, to first order in $V/c$ by $V\mu_{\rm flow}/c^{2}$, with the moment
of the flow $\mu_{\rm flow}=\frac12\bigl|\int\bm r\times\rho\bm
v\,d^{3}r\bigr|$, the magnetic moment divided by the charge. This is
the electric dipole moment that a moving magnetic dipole carries. For
$r_{0}\gg\lC$ the moment is that of $g=2$, $\mu_{\rm flow}\to\hbar/2m$,
and the shift becomes $(V/c)\,\hbar/2mc$, at most the radius
$\hbar/2mc$ of the rotational mode. This is M{\o}ller's radius $S/mc$
of a body with spin $S$: the centroid of its energy shifts by
$VS/mc^{2}$ between frames, and a body smaller than $S/mc$ would
require energy flowing faster than
light~\cite{Moller1949,CostaNatario2014}. For wave packets that carry
angular momentum, this transverse shift has been analysed as a
relativistic Hall effect~\cite{BliokhNori2012}. For the electron it coincides
with the radius of the rotational mode and with the ring radius
$a_{\rm KN}$ of the Kerr--Newman solution noted after
Eq.~\eqref{eq:mu_dirac}. With $g=2$ the centroid of the charge shifts,
to first order, by the same amount as the centroid of the energy; for a
classical body whose charge is distributed like its mass, $g=1$, it
would shift by half as much.

For the packet of Fig.~\ref{fig:candidate} the moment of the flow is
smaller. At $r_{0}=\lC/2$ it is $\mu_{\rm flow}=0.36\,\hbar/2m$, because
the packet contains momenta up to about $mc$, whose contributions are
reduced by about $mc^{2}/E_{p}$; it approaches $\hbar/2m$ only for
$r_{0}\gg\lC$ ($0.96\,\hbar/2m$ at $r_{0}=5\lC$). Accordingly the
centroid shifts by $0.18\,(V/c)\lC$ for small $V$ and by $0.20\,\lC$
at $V=0.9\,c$ [Fig.~\ref{fig:motion}(g)]. The value $g=2$ of
Eq.~\eqref{eq:mu_dirac} refers to the electron at rest and is not
affected. The reduced moment of the localized free packet is a further
reason why its correspondence with the rotational mode is only
qualitative.

The mean momentum thus appears in the part without winding and the
momentum spread in the part with winding. A boost changes the first and
redistributes the second, but it does not remove the uncertainty that
produces the circulation.

\section{Decoupling of the mode weighting}
\label{sec:decoupling}

\subsection{Multipole content and the weight of the electron line}
\label{sec:multipole}

A virtual photon of wave vector $\bm k$ couples to the rotational mode
through $e^{i\bm k\cdot\bm r}$, with $\bm r$ on the circulation of
radius $R$. Its multipole expansion (Rayleigh's expansion),
$e^{i\bm k\cdot\bm r}=\sum_{l}i^{l}(2l+1)\,j_{l}(kR)\,
P_{l}(\hat{\bm k}\cdot\hat{\bm r})$, with $k=|\bm k|$, the spherical
Bessel functions $j_{l}$, $j_{0}(x)=\sin x/x$ and
$j_{1}(x)=\sin x/x^{2}-\cos x/x$, and the Legendre polynomials $P_{l}$,
assigns to the multipole of order
$l$ the share $(2l+1)\,j_{l}^{2}(kR)$ of the coupling, averaged over the
orientations of the circulation. The shares add up to one, since
$|e^{i\bm k\cdot\bm r}|=1$,
\begin{equation}
  \sum_{l=0}^{\infty}(2l+1)\,j_{l}^{2}(kR)=1 .
  \label{eq:completeness}
\end{equation}
A multipole of order $l$ can connect a state of angular momentum
$\frac12$ to itself only if $l\le1$ (triangle rule). Only these
multipoles act within the four-state space that carries the electron
line, and their share is the weight of the electron line,
\begin{equation}
  \begin{split}
  W_{e}(K)&=j_{0}^{2}(KR)+3\,j_{1}^{2}(KR)\\
          &=1-\tfrac{1}{45}(KR)^{4}+O\bigl((KR)^{6}\bigr),
  \end{split}
  \label{eq:We}
\end{equation}
where, following Ref.~\cite{Rembe2026a}, a virtual photon is weighted
through the Euclidean modulus $K=|K_{E}|$ of its four-momentum. The
multipoles with $l\ge2$ necessarily lead out of the four-state space.
Their share,
\begin{equation}
  1-W_{e}(K)=\sum_{l=2}^{\infty}(2l+1)\,j_{l}^{2}(KR),
  \label{eq:oneminusWe}
\end{equation}
is the part of the photon coupling that the electron line cannot carry.

The dipole enters Eq.~\eqref{eq:We} with its full weight $3j_{1}^{2}$.
A strict projection of the rigid circulation onto the four states would
keep only one third of it,
$W=j_{0}^{2}+j_{1}^{2}=1-\frac29(KR)^{2}+\dots$, and give the electron
line a charge radius, in contradiction with the equivalence of
Sec.~\ref{sec:dirac}. The full dipole weight is fixed by the
equivalence, not by the geometry of the ring. The term of order
$K^{2}$ is absent, since all multipoles with $l\ge2$ start at order
$K^{4}$.

The weight~\eqref{eq:We} is flat below the Compton scale, falls to
$\frac12$ at $K=3.09\,\kC$ for $R=R_{\rm eff}$ (at $5.35\,\kC$ for
$R=\lC/2$) and decreases on average as $2/(KR)^{2}$ for large $K$. It
is an entire function of $K^{2}$, so that its continuation introduces no
poles; for timelike momenta it grows exponentially, and its use is restricted
here to the Euclidean evaluation.

$W_{e}$ takes the place of the object-relative weight of
Ref.~\cite{Rembe2026a}, derived instead of prescribed. Its
complement~\eqref{eq:oneminusWe} sets in at the Compton scale, where
photon wavelengths begin to resolve the mode.

\subsection{The deficit of the electron line}
\label{sec:deficit}

Inserting $W_{e}$ on the photon line of the one-loop vertex and
evaluating the anomalous magnetic moment and the slope of the Dirac
form factor at zero momentum transfer (App.~\ref{app:numerics}) gives
Table~\ref{tab:deficit}. This is the case in which the electron line
alone carries the coupling. The hard transition of
Ref.~\cite{Rembe2026a}, $W=1$ below $k_{c}$ and $W=(k_{c}/K)^{3}$ above,
is included for comparison.
\begin{table}[t]
\caption{Change of the one-loop form factors when the photon line
carries only the weight of the electron line, Eq.~\eqref{eq:We}.
$\Delta a_{e}$ in units of the Schwinger term $\alpha/2\pi$; $\Delta_{1}$
is the change of $F_{1}'(0)$ in units of $(\alpha/2\pi)\,m^{-2}$;
$\Delta E_{2S}=203.8\,\mathrm{MHz}\times\Delta_{1}$ for hydrogen. The
hard transition is the profile of Ref.~\cite{Rembe2026a} with
$k_{c}=\kC$.}
\label{tab:deficit}
\begin{ruledtabular}
\begin{tabular}{lccc}
Weight & $\Delta a_{e}/(\alpha/2\pi)$ & $\Delta_{1}$ &
$\Delta E_{2S}$ [MHz]\\ \hline
Hard transition & $-0.0864$ & $-0.1604$ & $-32.7$\\
$W_{e}$, $R=\lC/2$ & $-0.0038$ & $-0.0180$ & $-3.7$\\
$W_{e}$, $R=R_{\rm eff}$ & $-0.0172$ & $-0.0497$ & $-10.1$\\
\end{tabular}
\end{ruledtabular}
\end{table}

Because $W_{e}$ deviates from one only at fourth order in $KR$, the
deficit is smaller than for the hard transition; for $R=R_{\rm eff}$ by a
factor of about three in the Lamb shift and about five in the anomalous
magnetic moment. It is nevertheless excluded: the anomalous magnetic
moment is known to a relative precision of $10^{-10}$~\cite{Fan2023},
and the 2S Lamb shift to well below a megahertz. The weighting can
therefore not act relative to the mode with the electron line carrying
only $W_{e}$. Either the share~\eqref{eq:oneminusWe} is returned,
completely, by another channel, or the weighting does not act on this
photon line at all.

\subsection{Excited states do not compensate}
\label{sec:excited}

The multipoles $l\ge2$ lead to states of higher angular momentum. For
the rotational mode a state $j$ has the energy $2j\,mc^{2}$, which for
$j\ge\frac32$ coincides with the thresholds of states of $2j$ particles
of the same total spin and charge, $e^{-}e^{+}e^{-}$ and so on. It is
therefore natural to ask whether these states, as intermediate states
of the vertex, return the missing coupling.

As a model, the intermediate electron line carrying the weight
$1-W_{e}(K)$ is replaced by a spin-$\frac12$ propagator of mass $M$,
coupled through $\gamma^{\nu}$ to the virtual photon; the external
photon couples diagonally to the line of mass $M$, so that the
Ward--Takahashi identity for the external photon remains intact. Two
assignments of masses are compared: all excited weight at a common
mass $M$, and each multipole $l\ge2$ at $M_{l}=(2l-1)m$, the lowest
state it reaches. The results are given relative to the deficit of
Table~\ref{tab:deficit}, which a complete compensation must reproduce
with ratio one in both form factors (Table~\ref{tab:pairs}).
\begin{table}[t]
\caption{Contribution of excited intermediate states of mass $M$ to the
anomalous moment and to the slope of $F_{1}$, relative to the deficit
of the electron line ($R=R_{\rm eff}$, Feynman gauge).}
\label{tab:pairs}
\begin{ruledtabular}
\begin{tabular}{lcc}
$M/m$ & magnetic & charge slope \\ \hline
1 & 1.00 & 1.00 \\
1.5 & 2.95 & 0.90 \\
2 & 5.03 & 0.79 \\
3 & 8.22 & 0.59 \\
5 & 10.40 & 0.34 \\
9 & 9.07 & 0.14 \\
17 & 5.93 & 0.04 \\
33 & 3.33 & 0.01 \\
$M_{l}=(2l-1)m$ & 14.46 & 0.40 \\
\end{tabular}
\end{ruledtabular}
\end{table}

For every mass above the electron mass the magnetic ratio exceeds one
and the charge ratio lies below one. The first is the familiar
enhancement of a magnetic moment by a heavier intermediate fermion
through chirality flip on the internal line; the second is the
suppression of the charge distribution by a heavier intermediate state.
Since the two ratios move in opposite directions, no distribution of
positive weights over masses $M>m$ reaches one in both. With the
multipole assignment the remaining deviation from quantum
electrodynamics is $\Delta a_{e}=+0.23\,\alpha/2\pi$ and $\Delta
E_{2S}=-6.1\,\mathrm{MHz}$ for $R=R_{\rm eff}$, and $+0.12\,\alpha/2\pi$
and $-1.1\,\mathrm{MHz}$ for $R=\lC/2$.

The numbers of Table~\ref{tab:pairs} are model dependent. For $M\neq m$
a $\gamma^{\nu}$ transition to the virtual photon is not gauge
invariant, so that results computed in Feynman gauge change with the
gauge. A consistent treatment would require conserved transition
currents, magnetic transitions of the type $\sigma^{\mu\nu}k_{\nu}$,
derived from the current of the rotational mode. Two statements survive
the model dependence. The only case in which the excited channel
returns the deficit exactly in both form factors and without gauge
dependence is $M=m$: there Eq.~\eqref{eq:completeness} restores the
full photon weight on an unchanged electron line, and the one-loop
vertex is that of quantum electrodynamics. And excited states at
$2j\,mc^{2}$, being real multi-particle states heavier than the
electron, are not the channel that does so. Whether a channel at the
electron mass exists is examined next.

\subsection{No physical channel returns the complement}
\label{sec:positivity}

Section~\ref{sec:excited} leaves one possibility: a channel at the
electron mass that couples to the electron line with the same vertex
and carries, at each Euclidean momentum $K$, the share $1-W_{e}(K)$ of
the photon line. In the one-loop vertex such a channel enters as an
exchange between two points of the electron line with the propagator
\begin{equation}
  D_{\rm c}(K)=\frac{1-W_{e}(K)}{K^{2}},
  \label{eq:Dc}
\end{equation}
so that $D_{\rm c}$ and the weighted photon line $W_{e}/K^{2}$ add up to
the unweighted $1/K^{2}$.

If the channel consists of physical intermediate states, its propagator
has the K\"all\'en--Lehmann form~\cite{Kallen1952,Lehmann1954}
\begin{equation}
  D_{X}(K)=\int_{s_{0}}^{\infty}ds\,\frac{\sigma(s)}{K^{2}+s},
  \qquad \sigma(s)\ge0,
  \label{eq:KL}
\end{equation}
with $s_{0}=4m^{2}c^{2}/\hbar^{2}$ for states that contain an
electron--positron pair. The positivity of $\sigma$ follows from the
positive norm of the states. A function of this form is positive at
$K=0$, $D_{X}(0)=\int ds\,\sigma(s)/s>0$, and decreases monotonically
with $K^{2}$. The complement~\eqref{eq:Dc} does the opposite: it
vanishes at $K=0$, as $K^{2}R^{4}/45$, and increases. No $\sigma\ge0$
reproduces it. Vertex factors polynomial in $K$ do not change this:
$W_{e}$ is an entire function of $K^{2}$ that is not a polynomial,
whereas a sum over physical states has a branch cut that begins at
$K^{2}=-s_{0}$ and is entire only if $\sigma$ vanishes. The complement
can therefore not be supplied by any channel of physical intermediate
states, virtual electron--positron pairs included. It could be supplied
only through nonlocal couplings of such states, which would carry the
same non-spectral structure as $W_{e}$ itself.

The size of the pair channel in quantum electrodynamics confirms this.
At one loop the pair states contribute to the photon propagator with
$\sigma(s)=(\alpha/3\pi)\,s^{-1}(1-s_{0}/s)^{1/2}(1+s_{0}/2s)$, and their
share of the propagator at momentum $K$, $K^{2}D_{X}(K)$, is what makes
the fine-structure constant run. Table~\ref{tab:positivity} compares it
with the share $1-W_{e}$ that the complement would require. The pair
states fall short by two to three orders of magnitude: their share is
of the order $\alpha/3\pi$, the complement is of order one at a few
$\kC$.
\begin{table}[t]
\caption{Share $1-W_{e}(K)$ of the photon line that a compensating
channel would have to carry ($R=R_{\rm eff}$), compared with the share
$K^{2}D_{X}(K)$ of the one-loop pair states of quantum electrodynamics,
Eq.~\eqref{eq:KL}.}
\label{tab:positivity}
\begin{ruledtabular}
\begin{tabular}{lccc}
$K/\kC$ & $1-W_{e}$ & $K^{2}D_{X}$ & ratio \\ \hline
1 & 0.011 & $1.4\times10^{-4}$ & 82 \\
2 & 0.14 & $4.5\times10^{-4}$ & 320 \\
3.09 & 0.50 & $8.1\times10^{-4}$ & 620 \\
5 & 0.95 & $1.4\times10^{-3}$ & 700 \\
\end{tabular}
\end{ruledtabular}
\end{table}

The weighted photon line is itself not of the form~\eqref{eq:KL}:
$W_{e}/K^{2}=1/K^{2}-D_{\rm c}$ differs from the massless pole by a
non-spectral entire part. On photon lines attached to charged particles
the weighting can therefore act neither alone, which experiment
excludes (Sec.~\ref{sec:deficit}), nor together with a compensating
channel, which positivity excludes. The photon coupled to a charge is
the unweighted photon of quantum electrodynamics. This holds for
internal and for external lines: a real photon that is emitted,
absorbed or scattered by a charge is attached to it at a vertex, and
Compton scattering, bremsstrahlung and pair production, which are
measured far above the Compton wave number, are those of quantum
electrodynamics. $W_{e}$ and
$1-W_{e}$ describe how the coupling would be divided relative to the
mode, not two physical contributions, so that neither $R$ nor the form
of $W_{e}$ enters any observable. This confines the weighting to the
counting of free modes.

The exclusion extends beyond $W_{e}$. For any weight whose deviation
from one sets in more slowly than $K^{2}$, the complement vanishes at
$K=0$ and is not of the form~\eqref{eq:KL}; this includes the hard
transition of Ref.~\cite{Rembe2026a}, which equals one below $k_{c}$. A
weight that deviates at order $K^{2}$, such as a Pauli--Villars factor,
has a complement of spectral form, a heavy photon, but with that
channel added the line is again unweighted. $W_{e}$ adds that a weight
derived from the extension of the mode does not escape the exclusion,
so that the extension of the mode cannot appear as a smeared coupling
(Sec.~\ref{sec:consequences}).

How a thinned mode spectrum can leave these amplitudes unchanged is
indicated by the conservation laws. An interaction takes the energy and
momentum that its vertices require from the modes available near that
energy and momentum. What it depends on is not the number of modes per
frequency interval but the product of that number and the squared
coupling of each mode at the position of the charge, the local density
of modes. In ordinary field theory this product is fixed by the
equal-time commutation relation of the field, a local sum rule: in a
quantization volume $V_q$ the number of modes grows as $V_q$, the
squared coupling of each mode falls as $1/V_q$, and the product does not
depend on $V_q$. The amplitudes of charged particles require this local
density, not the number of modes, to be that of the unthinned field. If
fewer modes carry it, each carries more at the charge, and the
propagator between points of a charged line at separations small
compared with the inverse mode spacing, the Green function of the local
field equation, is unchanged. The normalization of the modes, however,
ties their number to their local density integrated over the volume, so
that a spectrum that keeps the full local density at every charge can
be thinned only away from the charges; how this comes about is open
(Sec.~\ref{sec:open}).

Two familiar cases show the same structure. A cavity changes the rate
of spontaneous emission into a resolved
mode~\cite{Purcell1946,HarocheKleppner1989}, but it leaves the Coulomb
interaction at distances small compared with its size unchanged,
although that interaction is also mediated by photons: an exchange
shorter than the inverse mode spacing sums over many modes, and only
their completeness remains, which no cavity can change. Likewise, an
atom probed at a frequency large compared with all of its transition
frequencies responds as a free electron, as in Thomson scattering:
within one period of the probe the binding has no time to act, and the
response is fixed by the Thomas--Reiche--Kuhn sum
rule, which follows from the canonical
commutator of position and momentum and does not depend on how the
oscillator strength is distributed over the
levels~\cite{BetheSalpeter1957}. In both cases the redistribution is
real and observable on resolved scales, and a process too fast to
resolve it sees only the total.

For the mode spacing of Eq.~\eqref{eq:master} with a localization
radius not smaller than a quarter wavelength, $R\ge\pi/(2K)$,
$\Delta k\lesssim K^{3}/\kP^{2}$, a virtual photon of momentum $K$,
which exists for about $1/cK$, averages over a range of wave numbers
that exceeds the spacing by the factor $(\kP/K)^{2}$; below the Planck
scale the condition for the sum rule to apply is always met. A sum that
counts the modes, such as a vacuum energy with half a quantum per mode,
is not fixed by the local density at the charges and can show the
thinning. This is a
picture, not a derivation (Sec.~\ref{sec:open}). The distinction of
Ref.~\cite{Rembe2026a} between persistent quanta and short-lived
fluctuations thus becomes one between quanta attached to a charge, real
or virtual, which are unweighted, and modes counted without being
attached.

\subsection{Consequences}
\label{sec:consequences}

With the weighting confined to the counting of free modes, the
following holds.

\begin{enumerate}
\item All observables of charged particles are those of quantum
  electrodynamics: the anomalous magnetic moment, the Lamb shift, the
  vacuum polarization, the running of the fine-structure constant and
  the cross sections of processes with real photons.
  The additional structure on the electron side required in
  Ref.~\cite{Rembe2026a} is not a compensating contribution: the
  weighting does not act on photon lines attached to charges, and the
  deficit of Sec.~\ref{sec:deficit} does not arise.
\item The weighting can act only where free modes are counted. A
  homogeneous contribution to the vacuum energy requires modes that
  remain coherent over the causal region. Photons are absorbed and
  re-emitted by charged matter and lose that coherence, so that among
  the known fields only the gravitational field contributes in this
  way~\cite{Rembe2026b}. The Casimir energy, a difference of mode sums
  between boundaries, is not changed at accessible
  scales~\cite{Rembe2026a}.
\item On the electron line the photon weight is one. The one-loop
  finiteness of the weighted photon line established in
  Ref.~\cite{Rembe2026a} does not carry over to physical amplitudes of
  charged particles. The self-energy diverges logarithmically, as in
  quantum electrodynamics~\cite{Weisskopf1939}. Its size depends on where
  the photon coupling ends, which the present work does not determine;
  if it ended at the Planck scale, the mass shift would be
  $\delta m\approx(3\alpha/2\pi)\,m\ln(m_{P}/m)\approx0.18\,m$, and the
  mass subtraction would be a finite conversion between bare and
  observed mass.
\item The electromagnetic self-energy of the electron, including its
  part from photon momenta above the Compton scale, belongs to its mass.
  It must gravitate as inertial mass, since otherwise materials with
  different electron content would fall differently. A weighting of free
  graviton modes must not alter this. This is a condition on the
  framework, not a prediction.
\item The coupling is local. The rotational mode is extended, like a
  mode of a cavity, but its quantum is exchanged at a point, as a cavity
  photon is absorbed by an atom much smaller than the cavity; the mode
  determines the probability of where the interaction takes place. A
  coupling smeared over the mode would leave the electron line with the
  weight $W_{e}$, which experiment excludes, or require a compensating
  channel, which positivity excludes (Secs.~\ref{sec:deficit}
  and~\ref{sec:positivity}). The extension of the mode enters observables
  only through its wave function.
\end{enumerate}

\section{Discussion}
\label{sec:discussion}

\subsection{Scope}

The rotational mode is a description of the electron that is equivalent
to the Dirac equation. It contains the zitterbewegung picture (Sec.~\ref{sec:mode}) and
realizes its algebra on the configuration space of a
rotation~\cite{BoppHaag1950}. It determines
neither the mass nor the charge; both enter as parameters, as they
do in the Standard Model, where the electron Yukawa coupling is free.

What the construction adds is twofold. It gives a picture of the Dirac
electron on the Compton scale, at which the Bethe integral ends, and
with it a determination of where an object-relative weighting can act:
not on photon lines attached to charges, at most in the counting of
free modes. And it removes the apparent conflict between the point-like
electron of scattering experiments and its spin and magnetic moment.
Scattering tests whether the charge couples at a point, not whether the
electron is a point; in a scattering experiment the electron is in a
momentum state and not localized at all. Spin and magnetic moment
belong to the extended mode, as circulating flows of momentum and
charge~\cite{Ohanian1986,Sebens2019}, while its quantum is exchanged
locally (Sec.~\ref{sec:consequences}). The
two results are one: the measured anomalous magnetic moment and Lamb
shift require the coupling to be local, and a local coupling to an
extended mode is what reconciles point-like scattering with spin.
Wave--particle duality is then a property of quantized fields in
general: the wave is the mode, which determines with what probability
an exchange takes place where, and the particle is its quantum,
exchanged at a point. This is the reading of quantum field
theory~\cite{Hobson2013}; what the rotational mode adds is that spin and magnetic moment, which a point particle cannot carry as a flow and which were therefore called intrinsic, belong to the mode as well. In this picture the electron differs from the photon in that its mode holds at most one quantum. Why an exchange takes place at one point rather than another is not addressed here. The Dirac theory is not altered; the construction makes explicit what it describes.

\subsection{Open points}
\label{sec:open}

The decoupling is established here as a consequence of experiment and
spectral positivity, not by a mechanism. What remains open is a
field-theoretic formulation in which one field carries a weighted count
of free modes and an unweighted propagator on lines attached to
charges. In ordinary quantum field theory the two are not independent:
the vacuum energy is the coincident-point limit of the same two-point
function that enters the loops. The framework requires that the vacuum
energy which gravitates be the resolved sum over the mode spectrum, not
this limit. Two observations point in that direction. The weighting
originates in the gravitational back-reaction of mode energy
(Sec.~\ref{sec:weighting}), which requires energy that a mode carries
persistently. And the local sum rule fixes the weight of the modes at a charge
independently of their number (Sec.~\ref{sec:positivity}). Integrated
over the volume, however, the local weight of the modes gives their
number; for an ordinary field equation this is the content of Weyl's
law, which fixes the asymptotic number of modes by the local form of
the equation~\cite{Weyl1912}. A consistent formulation must therefore
say where a spectrum that is complete at every charge is thinned, and
whether a thinned set of modes can remain complete for the local field.
The origin of the thinning in the gravitational self-interaction of
mode energy suggests where to look: by the equivalence principle such an
effect is not visible locally, at a charge, and appears only in the
count of modes referred to a global observer. Whether these
observations can be turned into a derivation is open.

The excited states of the rotational mode at $2j\,mc^{2}$ coincide in
energy, spin and charge with multi-particle thresholds. That they are
not the compensating channel is shown above; whether the correspondence
reflects the multi-particle continuum of the Dirac theory in rotational
form has not been examined.

The rotational mode takes $\mathrm{SU}(2)$ as its configuration space
(Sec.~\ref{sec:rotor}). For solitons this follows from the topology of
the field configuration~\cite{FinkelsteinRubinstein1968,ANW1983,
AucklySpeight2006,KruschSpeight2006}; for the electron no such
configuration is given, and the packet of Sec.~\ref{sec:candidate} is
a free Dirac packet, not a soliton.

\subsection{Testability}

The decoupling leaves no new effect in the observables of charged
particles. The framework is testable where the weighting acts, through
the vacuum energy of free modes~\cite{Rembe2026b}, and constrained by
the equivalence principle (Sec.~\ref{sec:consequences}).

\section{Conclusion}
\label{sec:conclusion}

The electron is described as a rotational mode, a wave function on the
rotation group with body projection $\pm\frac12$, the quantum form of
the zitterbewegung circulation at $c$ on the radius $\hbar/2mc$. Its
four states form a Dirac spinor: projected circulation direction,
position and spin axis give $\bal$, the zitterbewegung displacement and
$\beta\bSig$ with the common factor $s(s+1)/s^{2}=3$, the boost
generators close the Lorentz algebra, and the sense of circulation
distinguishes electron and positron. Coupled through the Dirac current
the mode has $g=2$; for spin $\frac12$ every angular structure of its
self-interaction is a scalar, so that no direction relative to the spin
and no velocity is singled out. In position space a localized Dirac
packet shows the circulation as the interference of a part without and a
part with phase winding, a ring of flow about a spherically symmetric
density; the part with winding stems from the momentum spread and, in
hydrogen-like ions, reduces the $g$ factor of the bound electron as found
by Breit. Brought together, two packets of the same spin vanish, two of
opposite spin share one packet. The packet is a candidate, not a
derivation.

Expanded in multipoles about the mode, a virtual photon acts within the
four states only through its monopole and dipole parts; their share is
$W_{e}$. It is flat below the Compton scale and falls above it. If the
weighting acted relative to the mode, $W_{e}$ alone would lower the
anomalous moment by $1.7\,\%$ and the 2S level by $10.1\,\mathrm{MHz}$.
Excited states at $2j\,mc^{2}$ cannot return the missing coupling, since
for any heavier intermediate state the magnetic and the charge form
factor change in opposite directions. Only a channel at the electron
mass with the same vertex could, and spectral positivity excludes that
physical intermediate states, virtual pairs included, form such a
channel. The weighting therefore does not act on photon lines attached
to charged particles. It decouples from all their observables and can
remain effective only in the counting of free modes, that is, in the
vacuum energy of modes that remain coherent over the causal region. The
mode is extended and its coupling local; this is what experiment
requires of the electron line, and it is what reconciles the point-like
scattering of the electron with its spin and magnetic moment. The
Compton scale at which the Bethe integral ends belongs to the electron,
as the scale of its Dirac structure, pictured here as a rotational
mode, not to a thinning of the photon.

\begin{acknowledgments}
Generative AI (Claude Opus 5.5 and partly Fable 5.2, Anthropic) was used to assist with derivations and calculations. The AI also helped with editing the text. The ideas for the content
of this paper — in particular, the introduction of the rotational mode
for the electron and the influence of momentum and energy conservation on the author's mode weight for solving the problems that were identified with AI (\cite{Rembe2026a}) for loop integrals with such a mode weight — are the author’s own. All results obtained with AI were reviewed and verified by the author, who remains fully responsible for the
scientific content of this manuscript.
\end{acknowledgments}

\appendix

\section{Projections on the rotational mode}
\label{app:projections}

Rotations are parametrized by Euler angles
$(\alpha_{E},\beta_{E},\gamma_{E})$ in the $z$-$y$-$z$ convention,
$u=R_{z}(\alpha_{E})R_{y}(\beta_{E})R_{z}(\gamma_{E})$, with
$\alpha_{E}\in[0,2\pi)$, $\beta_{E}\in[0,\pi]$ and
$\gamma_{E}\in[0,4\pi)$ on $\mathrm{SU}(2)$, and the normalized Haar
measure $\mathrm{d}\alpha_{E}\,\sin\beta_{E}\,\mathrm{d}\beta_{E}\,
\mathrm{d}\gamma_{E}/16\pi^{2}$. The states are
$\psi_{m_Lm_B}(u)=\sqrt2\,D^{1/2}_{m_Lm_B}(u)^{*}$. The body axes in the
laboratory are the columns of the rotation matrix $\mathcal R(u)$; the
spin axis is $\hat{\bm s}=\mathcal R\hat{\bm z}$, the direction of
circulation of the element at body angle $\gamma_{E}$ is
$\hat{\bm n}=\mathcal R\hat{\bm x}$, and the direction from the centre to
that element is $\hat{\bm e}=\mp\mathcal R\hat{\bm y}$, depending on the
sense of rotation. Matrix elements
$\langle\psi_{m_L'm_B'}|f|\psi_{m_Lm_B}\rangle$ were computed by
Gauss--Legendre quadrature in $\cos\beta_{E}$ and uniform grids in
$\alpha_{E}$ and $\gamma_{E}$ ($48\times48\times96$ points), and
decomposed in the basis $\tau_{a}\otimes\sigma_{b}$.
Equation~\eqref{eq:projections} holds with coefficients $\pm\frac13$ to
machine precision, and the generators \eqref{eq:generators} satisfy the
Lorentz algebra with a maximal deviation of $3\times10^{-15}$. The same
quadrature gives, for the two states with $m_B=+\frac12$,
$\sin^{2}\vartheta_{b}\to\frac23$ times the unit ($\vartheta_{b}=\beta_{E}$) and vanishing
projections of $\sin^{2}\vartheta_{b}\cos2\gamma_{E}$; for spin one with $m_B=1$
it gives $\sin^{2}\vartheta_{b}\to\mathrm{diag}(0.6,0.8,0.6)$.

\section{Evaluation of the vertex}
\label{app:numerics}

The vertex is evaluated at zero momentum transfer, where $F_{2}(0)$ and
the slope $F_{1}'(0)$ are defined, in Feynman gauge, with an internal
fermion of mass $M$ and the external electron on its mass shell; units
are $\hbar=c=m=1$. With Feynman parameters $x$, $y$ for the two fermion
lines and $z$ for the photon line, and a photon mass $\mu$, the
denominator at $q^{2}=0$ is
\begin{equation}
\Delta_{0}=(1-z)(M^{2}-z)+z\mu^{2}=z\,(t_{z}+\mu^{2}),
\label{eq:Delta0}
\end{equation}
with $t_{z}=(1-z)(M^{2}-z)/z$. The photon mass enters only through
$t_{z}+\mu^{2}$, the inverse propagator of a photon of Euclidean
momentum squared $t_{z}$; each value of $z$ corresponds to one photon
momentum. After the integration over $x$,
\begin{align}
F_{2}(0)&=\frac{\alpha}{2\pi}\int_{0}^{1}dz\,
\frac{2z(1-z)(2M-1-z)}{\Delta_{0}},\nonumber\\
F_{1}'(0)&=\frac{\alpha}{2\pi}\int_{0}^{1}dz\,\biggl[
\frac{z(1-z)+\frac13(1-z)^{3}}{\Delta_{0}}\nonumber\\
&\qquad+\frac{(z^{2}+M^{2}-4Mz)(1-z)^{3}}{6\,\Delta_{0}^{2}}\biggr].
\label{eq:F2F1}
\end{align}
For $M=1$ these are the integrals of Ref.~\cite{PeskinSchroeder1995}
with the integration over $x$ carried out; for $\mu\to0$ they give
$F_{2}(0)=\alpha/2\pi$ and $F_{1}'(0)=(\alpha/3\pi)[\ln(1/\mu)
-\frac38]$, the infrared behaviour that enters the Lamb shift. The
vertex is linear in the photon propagator $D(t)$: averaged over the
directions of the Euclidean photon momentum, it is an integral
$\int dt\,D(t)A(t)$ with a kernel $A$ that does not depend on $D$.
Changing the variable from $z$ to $t_{z}$ brings
Eq.~\eqref{eq:F2F1} to this form for every $D=1/(t+\mu^{2})$. These
functions determine $A$ uniquely, since a function is determined by
its Stieltjes transform, so that the weighted propagator $D=W(t)/t$ can
be inserted directly. The terms in $1/\Delta_{0}^{2}$ contain
$(t+\mu^{2})^{-2}=-\partial_{t}(t+\mu^{2})^{-1}$ and become, after
integration by parts, $W/t^{2}-W'/t$. Changes are computed with $W-1$
in place of $W$, so that the infrared divergence cancels; the
integration runs over $\ln t$. For the hard transition the method gives
$-0.0864$ and $-32.7\,\mathrm{MHz}$; the evaluation at finite momentum
transfer in Ref.~\cite{Rembe2026a} gave $-0.0858$. The 2S shift is
$\Delta E_{2S}=(\alpha^{5}mc^{2}/4\pi)\,\Delta_{1}=203.8\,\mathrm{MHz}
\times\Delta_{1}$.

For the excited channel the internal propagator carries the mass $M$,
the external spinors remain on the mass shell of the electron, and the
weight is $1-W_{e}(K)$. For the multipole assignment each multipole
$l=2,\dots,16$ is evaluated at its mass $M_{l}=(2l-1)m$; the remainder,
$l>16$, is placed at $M=33\,m$, which favours compensation.


\end{document}